\documentclass[a4paper,12pt]{article}
\usepackage[margin=2.5cm]{geometry}
\usepackage{setspace,indentfirst,footmisc,amsmath,amssymb,mathtools}
\usepackage[nosort]{cite}
\usepackage{tikz}
\usepackage{float}
\usepackage[colorlinks=true,allcolors=black]{hyperref}
\newcommand{\dif}{\mathop{}\!\mathrm{d}}
\numberwithin{equation}{section}

\makeatletter
\renewcommand\section{\@startsection {section}{1}{\z@}{-3.5ex \@plus -1ex \@minus -.2ex}{2.3ex \@plus.2ex}{\normalfont\large\sffamily\bfseries}}
\renewcommand\subsection{\@startsection{subsection}{2}{\z@}{-3.25ex\@plus -1ex \@minus -.2ex}{1.5ex \@plus .2ex}{\normalfont\normalsize\sffamily\bfseries}}
\makeatother
\begin{document}
\thispagestyle{empty}
\vbox{}\vspace{0.5cm}
\begin{center}
{\sffamily\LARGE Black rings in a five-dimensional magnetic Bertotti--Robinson universe}\\[10mm]
{\sffamily\large Kenneth Hong}\\[4mm]
{\sffamily\slshape Department of Physics, National University of Singapore, Singapore}\\[8mm]
\end{center}
\vspace{0.7cm}
\centerline{\sffamily\bfseries Abstract}
\bigskip
\noindent
We construct four families of black rings in five-dimensional Einstein--Maxwell theory in a magnetic Bertotti--Robinson universe, with asymptotically locally $\mathrm{AdS}_3\times S^2$ geometry. The solutions are obtained by magnetising singular vacuum seeds, with rotation introduced using the inverse scattering method. Three of the four families admit conically balanced branches. In particular, the magnetic Bertotti--Robinson background allows one static family and the ring rotating on its two-sphere to be balanced without rotation along the ring circle or magnetic flux through the horizon two-sphere. The other static family, which also arises as the static limit of the ring rotating along its circle, cannot be balanced. We study the rod structures, physical properties, exterior regularity and limiting geometries of these solutions, and establish stable causality in the open exteriors of both rotating families on the branches considered. We examine how the magnetic background distorts the intrinsic geometry of the horizons and modifies the equilibrium condition of the ring rotating along its circle. The spherical limits of both rotating families reproduce the rotating Einstein--Maxwell black hole obtained by Cisterna.
\newpage
\section{Introduction}
The discovery of the five-dimensional black ring \cite{EmparanReallRing}, with horizon topology $S^1\times S^2$, showed that stationary black holes in higher dimensions need not have spherical horizons. Together with the Myers--Perry solution \cite{MyersPerry}, it illustrates the failure of uniqueness in five-dimensional vacuum gravity. Dipole rings and doubly rotating rings \cite{DipoleRing,PomeranskySenkov} extend the range of possible physical parameters; see \cite{BlackHoleReview,BlackRingReview} for reviews. The positive-Yamabe restriction on horizon topology \cite{GallowaySchoen} accommodates ring horizons, while solutions such as black Saturn and the black di-ring \cite{BlackSaturn,DiRing} illustrate the additional possibilities afforded by disconnected horizons. The importance of interval data in distinguishing solutions is reflected in the vacuum uniqueness theorem of \cite{HollandsYazadjiev}.

A static vacuum black ring requires a conical singularity. This singularity can be removed by rotation along the ring circle, as in the Emparan--Reall solution, but not by rotation on the two-sphere alone, as in the Figueras solution \cite{Figueras}. External fields provide alternative mechanisms of equilibrium: static dipole rings can be supported by a magnetic field \cite{Ortaggio2005,YazadjievSaturn}, and gravitational distortions can support rings with rotation on the two-sphere \cite{Tavayef} or without rotation \cite{DistortedStatic}. Harrison transformations also modify the balance conditions of charged dilatonic rings \cite{KunduriLuciettiCharged}. In the thin-ring description of vacuum equilibrium \cite{Blackfold1,Blackfold2}, motion along the ring compensates for its effective tension.

Two distinct self-gravitating electromagnetic backgrounds are the Melvin universe \cite{Melvin} and the Bertotti--Robinson universe \cite{Bertotti,Robinson}. The former is the background of the magnetised black holes of Ernst \cite{Ernst}, whereas the latter is a homogeneous product geometry. In four dimensions the magnetic Bertotti--Robinson universe is locally $\mathrm{AdS}_2\times S^2$; a static black hole in this background was obtained by Alekseev and Garc\'ia \cite{AlekseevGarcia}. The Harrison transformation \cite{Harrison} and its higher-dimensional counterparts provide a means of constructing black objects in external fields, including rings in dilaton gravity \cite{YazadjievMagnetized}.

The five-dimensional magnetic Bertotti--Robinson universe is locally $\mathrm{AdS}_3\times S^2$, with magnetic flux through the two-sphere; related product geometries were studied in \cite{Bouchareb}. Cisterna \cite{Cisterna2026} obtained a static spherical black hole in this universe by applying a magnetic Harrison transformation to a singular vacuum seed. The singular rod structure is essential to obtaining the product asymptotics instead of the usual magnetised asymptotically flat geometry. Although magnetic product geometries also occur as near-horizon geometries \cite{StaticNearHorizon}, here they describe the asymptotic region. Rotating generalisations in Einstein--Maxwell theory and minimal supergravity were subsequently obtained by Cisterna~\cite{CisternaRotating2026}. We extend the construction to ring horizons, for which an additional finite axis introduces a further equilibrium condition.

The generalised Weyl formalism \cite{EmparanReallWeyl} describes the horizon topology through the directions of adjacent spacelike rods \cite{Harmark}. Rotation can be introduced using the inverse scattering method \cite{BelinskiZakharov,Pomeransky}. An integrable sector of five-dimensional Einstein--Maxwell theory was used to construct dipole rings in \cite{YazadjievIntegrable}; vacuum inverse scattering has likewise yielded rotating rings \cite{IguchiMishima,TomizawaNozawa}. Our procedure differs in that the vacuum seed is singular and the Killing field along which magnetisation is performed remains hypersurface-orthogonal. The magnetic transformation preserves the canonical determinant, allowing the rod endpoints to be retained throughout the construction.

We obtain two static and two singly rotating black-ring families in this background, three of which admit conically balanced configurations. The longitudinal static and Figueras rings can be balanced without rotation along the ring circle, whereas the magnetic background modifies the vacuum equilibrium condition of the Emparan--Reall ring. The different static limits of the two rotating families illustrate the role of the magnetic Killing direction. We also compare the intrinsic horizon geometry with that of the generating seeds and, for longitudinal magnetisation, with the corresponding ordinary vacuum rings. The spherical limits of the two rotating families describe the same rotating Einstein--Maxwell black hole obtained by Cisterna. 

In Sec.~2 we construct both static rings; in Secs.~3 and 4 we introduce rotation on the two-sphere and along the circle, respectively. For each solution we examine the rod structure, equilibrium and limiting geometries, distinguishing conical balance from smoothness at the rod junctions. We calculate the horizon Komar charges and examine the asymptotic behaviour for each configuration. Sec.~5 concludes with a discussion. In Appendix~A, we present the common rotating spherical limit and establish its correspondence with Cisterna's solution. Throughout, $\varphi$ denotes the ring circle and $\phi$ the azimuth on the horizon two-sphere. Magnetisation acts along $\varphi$ for the longitudinal static and Figueras rings, and along $\phi$ for the transverse static and Emparan--Reall rings. These terms designate the Killing direction used in the Harrison map, rather than a local magnetic-field vector. The turning points and parameters in each section refer to the corresponding solution.
\section{Static black rings}
The two static rings are obtained from distinct singular vacuum seeds by magnetisation along $\partial_\varphi$ and $\partial_\phi$, respectively. We first give the transformation and the relations common to both constructions.

We use the five-dimensional Einstein--Maxwell action
\begin{equation}
 I=\frac{1}{16\pi G_5}\int\dif^5x\sqrt{-g}\,(R-F_{\mu\nu}F^{\mu\nu}),\qquad F=\dif A.
\end{equation}
For a Ricci-flat seed admitting a hypersurface-orthogonal spacelike Killing vector $\partial_\eta$, write the metric as $\dif s_0^2=g_{\eta\eta}^{(0)}\,\dif\eta^2+\dif s_{0,\perp}^2$. The magnetic Harrison transformation in this normalisation is
\begin{gather}
 \dif s^2=\Lambda\,\dif s_{0,\perp}^2
 +\frac{g_{\eta\eta}^{(0)}}{\Lambda^2}\,\dif\eta^2,\\
 A=\frac{\sqrt{3}B g_{\eta\eta}^{(0)}}{2\Lambda}\,\dif\eta,
 \qquad \Lambda=1+B^2g_{\eta\eta}^{(0)}.
 \label{eq:common-harrison}
\end{gather}
The constant $k>0$ in each vacuum transverse coefficient is independent of the Harrison parameter. 

For both static seeds we use the generalised Weyl vacuum metric in canonical coordinates $(\rho,z)$, with four ordered turning points
\begin{equation}
 z_1<z_2<z_3<z_4,
\end{equation}
and introduce the notation
\begin{equation}
 R_i=\sqrt{\rho^2+(z-z_i)^2},\qquad
 \mu_i=R_i-(z-z_i),\qquad
 R_{ij}=\rho^2+\mu_i\mu_j,\qquad
 z_{ij}=z_i-z_j.
\end{equation}
We denote the Killing matrix and transverse coefficient of the original diagonal vacuum seed by $G_0$ and $f_0$, respectively, with the Killing coordinates ordered as $(t,\phi,\varphi)$. For the vacuum metrics obtained by inverse scattering, the corresponding quantities are denoted by $G$ and $f$. In the static case, $G=G_0$ and $f=f_0$. 

Let $g_0$ denote the squared norm of the magnetising
Killing vector in the vacuum metric and $f$ the
corresponding transverse metric coefficient.
In a canonical Killing basis adapted to a nonmagnetic
axis generated by $\partial_\vartheta$, the stationary
block satisfies $G_{tt}\ne0$ and
$G_{t\vartheta},G_{\vartheta\vartheta}=O(\rho^2)$
on approaching the interior of the axis.
Since its determinant is $-\rho^2/g_0$, the angular
period required for elementary flatness is
\begin{equation}
 \frac{(\Delta\vartheta)^2}{4\pi^2}=-\lim_{\rho\to0}fg_0G_{tt}.
\end{equation}
For a magnetic axis generated by $\partial_\eta$,
the corresponding expression is
\begin{equation}
 \frac{(\Delta\eta)^2}{4\pi^2}
 =\lim_{\rho\to0}\frac{\rho^2\Lambda^3 f}{g_0}.
\end{equation}

In the interior of a nondegenerate horizon rod,
we pass to a corotating Killing basis by a
transformation of unit determinant. The temporal
and nonmagnetic angular coefficients of the vacuum
metric take the forms $-\rho^2 A_H+O(\rho^4)$ and
$J_H+O(\rho^2)$, respectively, while the mixed
coefficient is of order $\rho^2$.
The canonical determinant condition then gives
$A_H J_H g_0^H=1$.
The Harrison factors cancel in both the surface
gravity and the horizon area density, giving
\begin{equation}
 \kappa^2=\frac{1}{f_H g_0^H J_H},\qquad
 \kappa\mathcal A_H
 =(z_{\rm right}-z_{\rm left})\Delta\vartheta\Delta\eta.
 \label{eq:common-horizon}
\end{equation}
Here $f_H$ and $g_0^H$ denote the values of $f$ and $g_0$ on the horizon, and the second relation follows from the constancy of the surface gravity. The horizon calculations below give open-rod restrictions and intrinsic horizon data. All horizons considered on the stated parameter branches are nondegenerate. In Gaussian-null coordinates $(v,r,x^a)$ adapted to the horizon, $g_{vv}=-2\kappa r+O(r^2)$. The usual extremal near-horizon scaling $r=\epsilon R$, $v=V/\epsilon$ would make this term $-2\kappa R\,\dif V^2/\epsilon$, so it does not give a finite limit here. The local normal behaviour is Rindler.
Regularity at the rod endpoints will be examined
separately for each solution.

For the rotating solutions, let $t'$ denote the axis-adapted time coordinate, $\vartheta$ the nonmagnetic angle and $\eta$ the magnetic angle. The primitive axial generator is $m=(\Delta\vartheta/2\pi)\partial_\vartheta$. With the Komar orientation for which a negative asymptotic mixed coefficient corresponds to positive angular momentum in the asymptotically flat limit, the gravitational horizon angular momentum is
\begin{equation}
 J[m]=\frac{1}{16\pi G_5}\int_{\mathcal H}\star\,\dif m^\flat.
\end{equation}
The Harrison transformation multiplies $m^\flat$ by $\Lambda$. On two-forms in the nonmagnetic sector the Hodge dual acquires a factor $\Lambda^{-1}$, since the volume density acquires a factor $\Lambda$ and the two inverse metrics contribute $\Lambda^{-2}$. The additional term $\star_0(\dif\log\Lambda\wedge m_0^\flat)$ has zero pullback to the horizon section, since $m$ is tangent to it. The electromagnetic Noether contribution also vanishes in the magnetic gauge patches, where $m\cdot A=0$. Thus the integral can be evaluated using the vacuum metric, with the periods of the magnetised solution.
Writing $h=\rho^2$ and using the stationary determinant $-h/g_0$, the integral over a horizon rod extending from $z_a$ to $z_b$ reduces to
\begin{equation}
 J[m]=\frac{\Delta\eta(\Delta\vartheta)^2}{16\pi^2G_5}
 \int_{z_a}^{z_b}\left[g_0G_{\vartheta\vartheta}^2
 \partial_h\left(\frac{G_{t'\vartheta}}{G_{\vartheta\vartheta}}\right)\right]_{h=0}\,\dif z.
\end{equation}
The gravitational horizon Komar mass associated with $\xi=\partial_{t'}$ is
\begin{equation}
 M_H=-\frac{3}{32\pi G_5}\int_{\mathcal H}\star\,\dif \xi^\flat
 =\frac{3\kappa'\mathcal A_H}{16\pi G_5}+\frac32\widehat\Omega J,
\end{equation}
Here $\kappa'$ and $\Omega'$ are the surface gravity and horizon angular velocity in the axis-adapted frame, and $\widehat\Omega=2\pi\Omega'/\Delta\vartheta$. The rotational term is absent in the static case. For the stationary vacuum block $K$, magnetisation replaces $K$ by $\Lambda K$. The diagonal matrix current changes by $h\partial_h\log\Lambda$, which vanishes on the open horizon. Thus, at fixed Killing normalisation and angular identification, the horizon mass is unchanged by magnetisation. These are gravitational horizon charges rather than conserved charges defined relative to the magnetic background. The Komar angular momentum associated with the magnetising Killing vector vanishes, since its metric dual is proportional to $\dif\eta$. The Maxwell electric charge also vanishes for all four configurations, since the pullback of $\star F$ to a spatial charge surface at constant adapted time is zero.

\subsection{Magnetisation along the ring circle}
\subsubsection{Construction}
\begin{figure}[htbp]
\centering
\begin{tikzpicture}[x=1.15cm,y=0.85cm,font=\small]
\tikzset{positive/.style={line width=2.2pt},negative/.style={line width=2.2pt,dashed}}
\draw[gray!65,densely dotted] (1.8,-0.35) -- (1.8,3.45);
\node[below] at (1.8,-0.35) {$z_1$};
\draw[gray!65,densely dotted] (3.45,-0.35) -- (3.45,3.45);
\node[below] at (3.45,-0.35) {$z_2$};
\draw[gray!65,densely dotted] (5.1,-0.35) -- (5.1,3.45);
\node[below] at (5.1,-0.35) {$z_3$};
\draw[gray!65,densely dotted] (6.749999999999999,-0.35) -- (6.749999999999999,3.45);
\node[below] at (6.749999999999999,-0.35) {$z_4$};
\node[left] at (-0.2,3) {$ t $};
\draw[gray!65,thin] (0,3) -- (8.549999999999999,3);
\draw[positive,<-] (0,3) -- (1.8,3);
\node[above=3pt] at (0.9,3) {$ +\frac12 $};
\draw[positive,-] (3.45,3) -- (5.1,3);
\node[above=3pt] at (4.275,3) {$ +\frac12 $};
\node[left] at (-0.2,1.9) {$ \phi $};
\draw[gray!65,thin] (0,1.9) -- (8.549999999999999,1.9);
\draw[positive,<-] (0,1.9) -- (3.45,1.9);
\node[above=3pt] at (1.725,1.9) {$ +\frac12 $};
\draw[positive,-] (5.1,1.9) -- (6.749999999999999,1.9);
\node[above=3pt] at (5.924999999999999,1.9) {$ +\frac12 $};
\node[left] at (-0.2,0.8) {$ \varphi $};
\draw[gray!65,thin] (0,0.8) -- (8.549999999999999,0.8);
\draw[negative,<-] (0,0.8) -- (1.8,0.8);
\node[above=3pt] at (0.9,0.8) {$ -\frac12 $};
\draw[positive,->] (6.749999999999999,0.8) -- (8.549999999999999,0.8);
\node[above=3pt] at (7.649999999999999,0.8) {$ +\frac12 $};
\draw[->] (0,-0.35) -- (8.749999999999998,-0.35) node[right] {$z$};
\end{tikzpicture}
\caption{Singular vacuum seed common to the longitudinal static and Figueras black rings. Solid and dashed thick segments denote line densities $+1/2$ and $-1/2$, respectively; thin segments have zero density. Arrows indicate semi-infinite rods. Rod lengths are schematic.}
\label{fig:static-seed}
\end{figure}
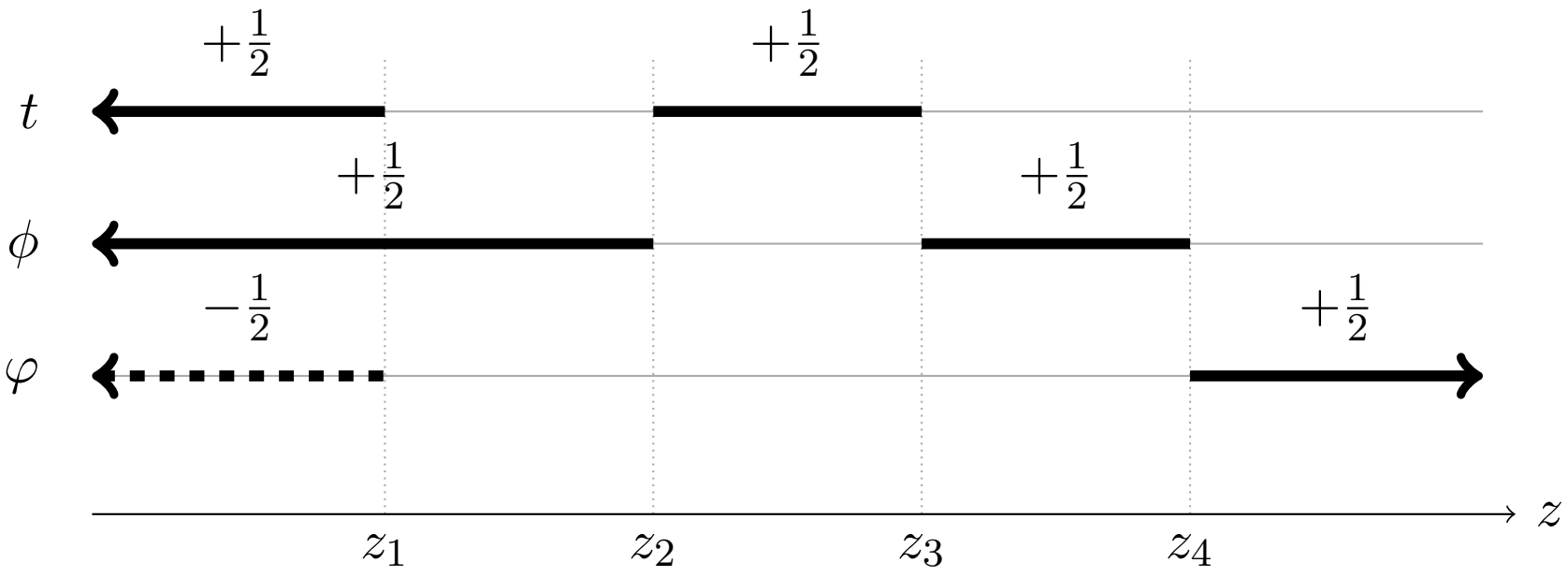

The vacuum seed metric is given by
\begin{align}
 \dif s_0^2={}&-\frac{\rho^2\mu_2}{\mu_1\mu_3}\,\dif t^2
 +\frac{\rho^2\mu_3}{\mu_2\mu_4}\,\dif\phi^2
 +\frac{\mu_1\mu_4}{\rho^2}\,\dif\varphi^2+k^2\frac{\rho^2\mu_1\mu_4R_{12}R_{23}^{2}R_{34}}
 {R_{11}R_{22}R_{33}R_{44}R_{13}R_{14}R_{24}}
 (\dif\rho^2+\dif z^2).
 \label{eq:seed}
\end{align}
The Killing matrix satisfies $\det G_0=-\rho^2$. Its rod structure and corresponding line densities are shown in Fig.~\ref{fig:static-seed}.
The finite timelike rod $z_2<z<z_3$ lies between two $\phi$ rods, as required for a ring horizon; the right semi-infinite rod is a $\varphi$ axis. The left semi-infinite rod, by contrast, has positive $t$ and $\phi$ densities and negative $\varphi$ density. It is singular in the vacuum seed. Magnetisation changes its leading behaviour to that of a rotational axis, while conical defects may remain on the finite rods.

\begin{figure}[htbp]
\centering
\setlength{\unitlength}{1mm}
\begin{picture}(145,24)
\put(2,10){\line(1,0){141}}
\linethickness{1.5pt}\put(57,10){\line(1,0){31}}
\multiput(27,10)(30,0){2}{\circle*{2}}
\multiput(88,10)(30,0){2}{\circle*{2}}
\put(27,4){\makebox(0,0){$z_1$}}\put(57,4){\makebox(0,0){$z_2$}}
\put(88,4){\makebox(0,0){$z_3$}}\put(118,4){\makebox(0,0){$z_4$}}
\put(14,17){\makebox(0,0){$\partial_\varphi$}}\put(42,17){\makebox(0,0){$\partial_\phi$}}
\put(72,17){\makebox(0,0){$\partial_t$}}\put(103,17){\makebox(0,0){$\partial_\phi$}}\put(132,17){\makebox(0,0){$\partial_\varphi$}}
\end{picture}
\caption{Rod structure of the longitudinal static black ring. The thick segment denotes the horizon.}
\label{fig:static-rods}
\end{figure}
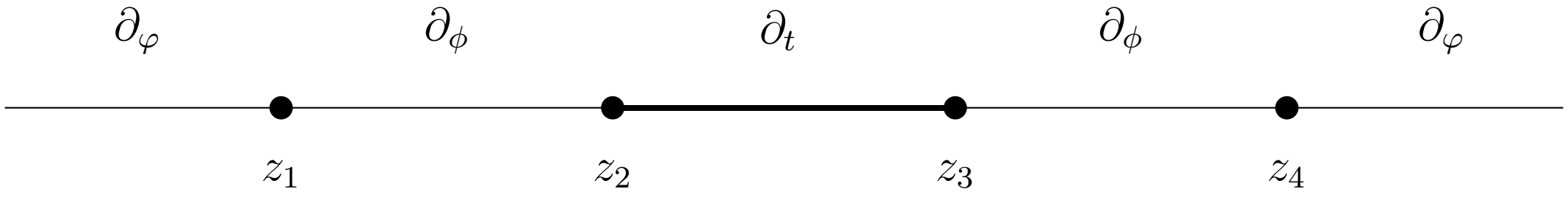

We keep the Harrison parameter $B$ arbitrary at this stage. Applying the transformation gives
\begin{equation}
\begin{aligned}[b]
 \dif s^2={}&\Lambda\bigg[
 -\frac{\rho^2\mu_2}{\mu_1\mu_3}\,\dif t^2
 +\frac{\rho^2\mu_3}{\mu_2\mu_4}\,\dif\phi^2\\
 &\qquad
 {}+k^2\frac{\rho^2\mu_1\mu_4R_{12}R_{23}^{2}R_{34}}
 {R_{11}R_{22}R_{33}R_{44}R_{13}R_{14}R_{24}}
 (\dif\rho^2+\dif z^2)\bigg]
 +\frac{\mu_1\mu_4}{\rho^2\Lambda^2}\,\dif\varphi^2,
\end{aligned}
\end{equation}
\begin{equation}
 A=\frac{\sqrt{3}B\mu_1\mu_4}
 {2(\rho^2+B^2\mu_1\mu_4)}\,\dif\varphi,
 \qquad \Lambda=1+B^2\frac{\mu_1\mu_4}{\rho^2}.
 \label{eq:magneticring}
\end{equation}
At large $R=\sqrt{\rho^2+z^2}$, with $x=z/R$, the seed coefficients in the nonmagnetic Killing directions are asymptotic to $\mp R(1+x)$, and the magnetic coefficient tends to $(1-x)/(1+x)$. The Harrison factor therefore gives a leading common multiplier $1+x+B^2(1-x)$ in the nonmagnetic directions. We select $B=1$ to obtain the homogeneous magnetic Bertotti--Robinson background (the opposite sign reverses the field). The constant $k$ remains arbitrary.
On the singular left vacuum rod the Harrison factor diverges, but the transformed metric has the leading behaviour of a $\varphi$ axis.  The resulting rod structure is shown in Fig.~\ref{fig:static-rods}. The two finite $\phi$ rods can carry a conventional conical membrane.

\subsubsection{Rod structure and balance}
On either finite $\phi$ axis, the elementary-flatness coefficient is
\begin{equation}
 K_\phi^2=\lim_{\rho\to0}\frac{g_{\phi\phi}}{\rho^2g_{\rho\rho}}.
\end{equation}
Thus magnetisation preserves the conical coefficients on these rods. Taking the limits on $z_1<z<z_2$ and $z_3<z<z_4$, respectively, gives
\begin{equation}
 K_{\phi,L}^2=\frac{2z_{31}z_{41}}{k^2z_{21}},\qquad
 K_{\phi,R}^2=\frac{2z_{41}z_{42}}{k^2z_{43}}.
\end{equation}
The relative coefficient is therefore
\begin{equation}
 \frac{K_{\phi,R}^2}{K_{\phi,L}^2}=\frac{z_{21}z_{42}}{z_{31}z_{43}}.
\end{equation}
For a common angular period $\Delta\phi$, the deficit on a given rod is $\delta_\phi=2\pi-K_\phi\Delta\phi$. Choosing the left finite rod to be elementary-flat fixes $\Delta\phi=2\pi/K_{\phi,L}$ and leaves
\begin{equation}
 \delta_{\phi,R}=2\pi\left[1-\sqrt{\frac{z_{21}z_{42}}{z_{31}z_{43}}}\right].
\end{equation}
A positive deficit or a conical excess corresponds to a conical membrane in the five-dimensional spacetime.

In particular, the relative finite-axis coefficient obeys
\begin{equation}
 \frac{K_{\phi,R}^2}{K_{\phi,L}^2}-1
 =\frac{z_{32}[z_{21}-z_{43}]}
 {z_{31}z_{43}}.
\end{equation}
When the left $\phi$ rod is regularised, a shorter right rod
$z_{43}<z_{21}$ produces a conical excess on the right, whereas
a longer right rod produces a deficit.  In the conventional defect
normalisation, the membrane tension is
\begin{equation}
 \mathcal T_{\phi,R}=\frac{\delta_{\phi,R}}{8\pi G_5}.
\end{equation}
This tension describes the local distributional stress of the conical membrane.

\label{sec:balance}
The two finite $\phi$ axes can be made regular with a common angular
period if and only if
\begin{equation}
 z_{43}=z_{21}.
 \label{eq:balance}
\end{equation}
The horizon rod remains nonzero, and the condition fixes one of the
three positive separations between successive turning points. On this
branch the two finite-axis coefficients coincide,
\begin{equation}
 K_{\phi,L}^2=K_{\phi,R}^2
 =\frac{2z_{31}z_{41}}{k^2z_{21}}.
\end{equation}
Together with the outer-axis coefficients $K_{\varphi,-}=K_{\varphi,+}=1/k$,
this gives the common regular periods
\begin{equation}
 \Delta\varphi=2\pi k,\qquad
 \Delta\phi=\frac{2\pi k\sqrt{z_{21}}}{\sqrt{2z_{31}z_{41}}}.
\end{equation}
Thus the conical membrane present for generic rod separations is absent.
The adjacent primitive rod vectors at $z_1$ and $z_4$ are the two
independent angular generators, with determinant of magnitude one.

For $\rho>0$, positivity of $\mu_i$ and $\Lambda$ ensures a smooth static exterior with $g^{tt}<0$. The horizon is nonextremal. On unbalanced branches no smoothness is assumed at the conical membrane attachment.

Near a turning point, set $z=z_k+u-v$, $\rho=2\sqrt{uv}$, write $\mu_i=uv a_i$ for $i<k$,
$\mu_k=2v$, and $\mu_i=b_i$ for $i>k$, where $a_i,b_i$ are positive analytic
functions near the origin. Inserting these expressions into the seed and
Harrison factor gives the following factors in the magnetised coefficients:
\begin{equation}
\begin{array}{c|cccc}
 &-g_{tt}&g_{\phi\phi}&g_{\varphi\varphi}&\Lambda f_0\\ \hline
z_1&1&v&u&(u+v)^{-1}\\
z_2&v&u&1&(u+v)^{-1}\\
z_3&u&v&1&(u+v)^{-1}\\
z_4&1&u&v&(u+v)^{-1}
\end{array}
\end{equation}
The remaining factors are positive analytic functions. Setting $X=2\sqrt{u}$, $Y=2\sqrt{v}$ and $S=(u+v)\Lambda f_0$ gives the transverse metric $S(\dif X^2+\dif Y^2)$. Elementary flatness matches the normalised angular coefficient divided by the squared polar radius to $S$ on each axis, yielding a smooth Cartesian extension by analyticity. The analogous matching by surface gravity yields a local Kruskal extension. After subtracting its constant axis value, the potential has factors $u$ at $z_1$ and $v$ at $z_4$. Thus all four endpoints of the balanced solution are smooth in regular local gauge patches.

The magnetic Bertotti--Robinson background allows the two finite-axis opening angles to coincide even in the absence of rotation. Since the flux through the
natural horizon two-sphere vanishes, the equilibrium should not be
identified without further analysis with the dipole--field force
mechanism of magnetised dipole rings.

\subsubsection{Physical properties}
The horizon rod $z_2<z<z_3$ lies between two $\phi$ axes and has the expected $S^1\times S^2$ topology, subject to the local endpoint identifications. Along its interior,
\begin{equation}
 \Lambda_H(z)=1+\frac{z_4-z}{z-z_1}=\frac{z_{41}}{z-z_1}.
\end{equation}
This is finite and positive on the open horizon rod.

With the timelike Killing vector normalised by the displayed metric, the surface gravity is obtained from
\begin{equation}
 \kappa^2=\lim_{\rho\to0}\frac{-g_{tt}}{\rho^2g_{\rho\rho}},\qquad z_2<z<z_3.
\end{equation}
The Harrison factor cancels between the timelike and radial coefficients. Substitution of the Weyl functions into the surface-gravity and area formulas gives
\begin{equation}
 \kappa=\frac{\sqrt{2z_{31}z_{41}z_{42}}}{kz_{32}},\qquad
 \mathcal A_H=\frac{kz_{32}^2\Delta\phi\Delta\varphi}{\sqrt{2z_{31}z_{41}z_{42}}}.
\end{equation}
The surface gravity is constant, and
\begin{equation}
 \kappa\mathcal A_H=z_{32}\Delta\varphi\Delta\phi,
 \qquad T_HS_H=\frac{z_{32}\Delta\varphi\Delta\phi}{8\pi G_5},
\end{equation}
where $T_H=\kappa/(2\pi)$ and $S_H=\mathcal A_H/(4G_5)$.
Both angular momenta and the electric charge vanish. The horizon Komar mass is
\begin{equation}
 M_H=\frac{3z_{32}\Delta\phi\Delta\varphi}{16\pi G_5}
 =\frac{3\pi k^2z_{32}}{4G_5}\sqrt{\frac{z_{21}}{2z_{31}z_{41}}},
\end{equation}
where the regular angular periods on the balanced branch have been used in the second equality.

The induced metric on a spatial section of the horizon is
\begin{align}
 \dif s_H^2={}& \frac{k^2z_{32}^2}{4z_{31}z_{42}(z-z_2)(z_3-z)}\,\dif z^2+\frac{(z_4-z)(z-z_1)}{z_{41}^2}\,\dif\varphi^2+\frac{2z_{41}(z-z_2)(z_3-z)}{(z-z_1)(z_4-z)}\,\dif\phi^2.
 \label{eq:horizonintrinsic}
\end{align}
Introducing a polar coordinate on the horizon two-sphere,
\begin{equation}
 z=z_2+\frac{z_{32}}{2}(1-\cos\theta),\qquad 0\leq\theta\leq\pi,
\end{equation}
puts this metric in the form
\begin{equation}
 \dif s_H^2=\frac{k^2z_{32}^2}{4z_{31}z_{42}}\,\dif\theta^2
 +\frac{(z_4-z)(z-z_1)}{z_{41}^2}\,\dif\varphi^2
 +\frac{z_{41}z_{32}^2\sin^2\theta}{2(z-z_1)(z_4-z)}\,\dif\phi^2.
 \label{eq:horizonintrinsicpolar}
\end{equation}
The $\phi$ circle collapses at $\theta=0,\pi$, whereas the $\varphi$ circle remains nonvanishing. The proper circumference of the latter is
\begin{equation}
 \mathcal C_\varphi(z)=\frac{\Delta\varphi}{z_{41}}
 \sqrt{(z_4-z)(z-z_1)}.
\end{equation}
At fixed seed rods and angular coordinate, the vacuum seed has
$g_{\varphi\varphi}^{(0)H}=(z_4-z)/(z-z_1)$, so the Harrison map changes the squared ring-circle radius by
\begin{equation}
 \frac{g_{\varphi\varphi}^H}{g_{\varphi\varphi}^{(0)H}}
 =\Lambda_H^{-2}=\frac{(z-z_1)^2}{z_{41}^2}.
\end{equation}
In particular, its values at the two poles obey
\begin{equation}
 \frac{\mathcal C_\varphi(z_3)}{\mathcal C_\varphi(z_2)}
 =\sqrt{\frac{z_{43}z_{31}}{z_{21}z_{42}}}.
\end{equation}
On the balanced branch, $z_{43}=z_{21}$, the polar circumferences coincide. In terms of the polar coordinate introduced above, the normalised circumference is
\[
 \frac{\mathcal C_\varphi(\theta)}{\mathcal C_\varphi(\pi/2)}
 =\sqrt{1-\frac{z_{32}^2}{z_{41}^2}\cos^2\theta}.
\]
It attains its maximum at the midpoint of the horizon rod ($\theta=\pi/2$) and its minimum at both poles. By contrast, the ordinary static vacuum metric given below in \eqref{eq:static-vacuum-standard} has $g_{\varphi\varphi}^H=2\ell^2(1-\mu^2)/(1+\mu x)$ at $y=-1/\mu$. Its circumference decreases monotonically with $x$, and the ratio of the larger to the smaller polar circumference is $\sqrt{(1+\mu)/(1-\mu)}$. The distinction is independent of the overall scale and angular period. The two-dimensional sections at fixed $\varphi$ are also non-round, with polar cone angles determined by the period of $\phi$ on the adjoining axes.

The electromagnetic field is purely magnetic.  Its potential is
\begin{equation}
 A=\frac{\sqrt{3}\mu_1\mu_4}{2(\rho^2+\mu_1\mu_4)}\,\dif\varphi,
\end{equation}
so that $F=\dif A$ has only $\rho\varphi$ and $z\varphi$
components.  The potential approaches the constant
$\sqrt3/2$ on the left semi-infinite $\varphi$ axis and zero
on the right semi-infinite $\varphi$ axis.  Thus, for a two-sphere joining the two axes, the flux magnitude is
\begin{equation}
 \left|\int_{S^2}F\right|=\frac{\sqrt{3}}{2}\Delta\varphi.
\end{equation}
The different constant axis potentials are accommodated by the usual
magnetic gauge patches.  In contrast, the pullback of $F$
to the natural horizon two-sphere at fixed $\varphi$ vanishes, since every
term of the two-form contains $\dif\varphi$.  The background magnetic flux
and the ring's horizon two-sphere flux therefore characterise different
cycles.

The invariant $F_{\mu\nu}F^{\mu\nu}$ is finite at a generic interior
point of the horizon.  Indeed, for $z_2<z<z_3$,
\begin{equation}
 A_\varphi\big|_H=\frac{\sqrt3}{2}
 \frac{z_4-z}{z_{41}},\qquad
 \partial_z A_\varphi\big|_H=-\frac{1}{z_{41}}
 \frac{\sqrt3}{2},
\end{equation}
while $\partial_\rho A_\varphi=O(\rho)$ and the horizon spatial
coefficients have positive finite limits.  On the interiors of the
outer $\varphi$ axes the potential differs from its respective constant
axis value by $O(\rho^2)$, consistently with a regular local gauge
patch.

To examine the asymptotic region, introduce
\begin{equation}
 \rho=\frac{r^2}{2}\sin2\theta,\qquad
 z=\frac{r^2}{2}\cos2\theta,\qquad \Theta=2\theta.
\end{equation}
Write $R=r^2/2$ and $x=\cos\Theta$. Rationalising the Weyl functions gives
\begin{equation}
 \mu_i=R(1-x)\left[1+\frac{2z_i/R}{\sqrt{1-2z_ix/R+z_i^2/R^2}+1-z_i/R}\right].
\end{equation}
The bracket is $1+z_i/R+O(R^{-2})$ uniformly on $-1\leq x\leq1$. In particular, the common polar factors can be extracted before expanding ratios of Weyl functions. At fixed turning points, $f_0\sim k^2(1+x)/(8R^2)$. With $B=1$ and $\widehat\varphi=\varphi/k$, the leading fields are
\begin{gather}
 \dif s^2\sim r^2(-\dif t^2+\dif\phi^2)
 +\frac{k^2}{r^2}\,\dif r^2
 +\frac{k^2}{4}(\dif\Theta^2+\sin^2\Theta\,\dif\widehat\varphi^2),\\
 F\sim\frac{\sqrt{3}k}{4}\sin\Theta\,
 \dif\Theta\wedge\dif\widehat\varphi.
\end{gather}
The local geometry is $\mathrm{AdS}_3\times S^2$ with radii $k$ and $k/2$. The regular magnetic period $\Delta\varphi=2\pi k$ gives a smooth asymptotic sphere and flux magnitude $\sqrt3\pi k$. The period of $\phi$ determines the quotient of the three-dimensional factor.

Uniformity at the poles follows by writing $\mu_i=R(1-x)M_i$, with $M_i$ analytic in $(R^{-1},x)$ and equal to unity at $R^{-1}=0$. Then
\begin{equation}
 R_{ij}=R^2(1-x)[1+x+(1-x)M_iM_j].
\end{equation}
The bracket tends uniformly to two. Substitution in the static metric cancels the apparent polar denominators; in particular, $\Lambda f_0=k^2[1+O(R^{-1})]/(4R^2)$. The magnetic angular coefficient contains $1-x^2$. Elementary flatness makes the two normalised sphere coefficients agree at both poles after extracting the polar factor, so their analytic difference is divisible by $1-x^2$. Thus the corrections are smooth in regular polar charts and are $O(r^{-2})$ in product frames, including two frame derivatives. The curvature approaches that of the product at the same order.

For all four families, write the stationary block as $-N^2\dif t'^2+g_{\vartheta\vartheta}(\dif\vartheta-\omega\dif t')^2$. Its leading form is $r^2[-(\dif t'+\sigma\dif\vartheta)^2+\dif\vartheta^2]$, with $\sigma=0$, $\alpha$ and $-1/C$ for the static, Figueras and Emparan--Reall cases, respectively. In the admissible ranges $1-\sigma^2>0$, $N^2g_{rr}$ approaches a positive constant and $\omega\to\sigma/(1-\sigma^2)$. For causal geodesics of conserved energy $E$ and angular momentum $L$,
\begin{equation}
 |\dot r|\leq\frac{|E-\omega L|}{N\sqrt{g_{rr}}}.
\end{equation}
Hence the asymptotic end cannot be reached in finite affine parameter; timelike geodesics cannot reach arbitrarily large $r$, since $(E-\omega L)^2/N^2\to0$.

\subsubsection{Limiting geometries}
Three limits connect the solution to known geometries. Removing the magnetic background recovers the static vacuum black ring. Collapsing the right finite $\phi$ rod gives the spherical black hole in magnetic Bertotti--Robinson spacetime, while shrinking the horizon rod gives the magnetic background. The limiting angular periods must be specified separately.

\par\medskip\noindent\emph{Static vacuum black ring.}\quad
Taking $z_1\to-\infty$ with $z_2,z_3,z_4$ and the Weyl coordinates fixed, with $k^2/(2z_{21})\to1$, $t=\bar t/\sqrt{2z_{21}}$ and $\varphi=\sqrt{2z_{21}}\bar\varphi$, sends the magnetic field to zero and $\Lambda$ to unity.  Suppressing the bars, the limiting metric is
\begin{align}
 \dif s^2={}&-\frac{\mu_2}{\mu_3}\,\dif t^2
 +\mu_4\,\dif\varphi^2+\frac{\rho^2\mu_3}{\mu_2\mu_4}\,\dif\phi^2+\frac{\mu_4R_{23}^{\,2}R_{34}}{R_{22}R_{33}R_{44}R_{24}}
 (\dif\rho^2+\dif z^2).
\end{align}
The Maxwell field vanishes in this limit.
To identify this metric with the standard static vacuum black-ring form, introduce
\begin{equation}
 \ell^2=\frac{z_{42}+z_{43}}2,\qquad \mu=\frac{z_{32}}{z_{42}+z_{43}},\qquad z_0=\frac{z_2+z_3}2.
\end{equation}
The coordinate transformation is
\begin{equation}
 \rho^2=\frac{4\ell^4(1-x^2)(y^2-1)(1+\mu x)(1+\mu y)}{(x-y)^4},\qquad
 z-z_0=\frac{\ell^2(1-xy)[2+\mu(x+y)]}{(x-y)^2}.
\end{equation}
The metric takes the static vacuum black-ring form~\cite{ChenHongTeo2011},
\begin{align}
\dif s^2={}&-\frac{1+\mu y}{1+\mu x}\,\dif t^2+\frac{2\ell^2(1+\mu x)}{(x-y)^2}\left[\frac{(1-\mu)\dif x^2}{(1-x^2)(1+\mu x)}\right.\notag\\
&\qquad\left.{}+\frac{(1-\mu)\dif y^2}{(y^2-1)(1+\mu y)}+(1-x^2)\,\dif\phi^2+(y^2-1)\,\dif\varphi^2\right].\label{eq:static-vacuum-standard}
\end{align}
Here $-1\leq x\leq1$ and $-1/\mu\leq y\leq-1$. With both asymptotic angular periods equal to $2\pi$, the finite axis has conical deficit $2\pi[1-\sqrt{(1+\mu)/(1-\mu)}]<0$, corresponding to a conical excess. The vacuum limit is taken before imposing magnetic balance.  Its finite horizon rod remains $z_2<z<z_3$, bounded by two $\phi$ rods.  As in the ordinary static ring, a supporting conical membrane is generically present.  The limit is understood locally away from the axis, with angular identifications treated separately.

\par\medskip\noindent\emph{Spherical black hole in magnetic Bertotti--Robinson spacetime.}\quad
When $z_4\to z_3$, the right finite $\phi$ rod disappears.  The horizon is then bounded by distinct rotational rods, giving the rod structure of a spherical black hole.  The limiting magnetic metric is
\begin{equation}
\begin{aligned}[b]
 \dif s^2={}&\left(1+\frac{\mu_1\mu_3}{\rho^2}\right)
 \bigg[-\frac{\rho^2\mu_2}{\mu_1\mu_3}\,\dif t^2
 +\frac{\rho^2}{\mu_2}\,\dif\phi^2\\
 &\qquad
 +\frac{k^2\rho^2\mu_1\mu_3 R_{12}R_{23}}
 {R_{11}R_{22}R_{33}R_{13}^2}
 (\dif\rho^2+\dif z^2)\bigg]
 +\frac{\mu_1\mu_3}{\rho^2(1+\mu_1\mu_3/\rho^2)^2}
 \,\dif\varphi^2,
\end{aligned}
\end{equation}
\begin{equation}
 A=\frac{\sqrt{3}\mu_1\mu_3}
 {2(\rho^2+\mu_1\mu_3)}\,\dif\varphi.
\end{equation}
After translating $z_2$ to zero and identifying $d=z_{21}$ and $\ell=z_{32}$, the specialisation $k^2=2z_{21}$ with $T=\sqrt{2z_{21}}t$ and $\Phi=\varphi/\sqrt{2z_{21}}$ reproduces the Weyl form of Cisterna's spherical black hole in a magnetic Bertotti--Robinson background~\cite{Cisterna2026}. The degeneration changes the horizon topology from $S^1\times S^2$ to $S^3$. The right finite $\phi$ rod, which supports the conical membrane in the generic ring, has disappeared. The remaining finite $\phi$ axis has conical coefficient
\begin{equation}
 K_{\phi}^2=\frac{2z_{31}^2}{k^2z_{21}},
\end{equation}
and is regular for
\begin{equation}
 \Delta\phi=2\pi\frac{k\sqrt{z_{21}/2}}{z_{31}}.
\end{equation}
The two outer $\varphi$ axes are regular for $\Delta\varphi=2\pi k$. Thus the spherical black-hole limit admits regular rotational axes without a supporting conical membrane. These periods are those of the limiting black hole; retaining an arbitrary angular identification from the generic ring need not give the regular spherical geometry.

The spherical degeneration is taken before imposing $z_{43}=z_{21}$, since the latter would require $z_{21}\to0$ as $z_{43}\to0$. Taking the vacuum limit of this spherical solution, with $z_1\to-\infty$ and $k^2/(2z_{21})\to1$, and using $t=\bar t/\sqrt{2z_{21}}$, $\varphi=\sqrt{2z_{21}}\,\bar\varphi$, gives
\begin{equation}
\dif s^2=-\frac{\mu_2}{\mu_3}\,\dif\bar t^2+\frac{\rho^2}{\mu_2}\,\dif\phi^2+\mu_3\,\dif\bar\varphi^2+\frac{\mu_3R_{23}}{R_{22}R_{33}}(\dif\rho^2+\dif z^2).
\end{equation}
The Maxwell field vanishes. Introducing $r_H^2=2z_{32}$ and coordinates
\begin{equation}
\rho=\tfrac12 r\sqrt{r^2-r_H^2}\sin2\theta,\qquad
z=\tfrac12(z_2+z_3)+\tfrac12(r^2-r_H^2/2)\cos2\theta,
\end{equation}
we obtain the five-dimensional Schwarzschild--Tangherlini metric
\begin{equation}
 \dif s^2=-\left(1-\frac{r_H^2}{r^2}\right)\dif\bar t^2
 +\left(1-\frac{r_H^2}{r^2}\right)^{-1}\dif r^2
 +r^2(\dif\theta^2+\cos^2\theta\,\dif\phi^2
 +\sin^2\theta\,\dif\bar\varphi^2).
 \label{eq:static-spherical-vacuum}
\end{equation}  
Both axes are regular for $\Delta\phi=\Delta\bar\varphi=2\pi$. These periods also follow from the spherical magnetic periods in the vacuum limit. Thus no conical membrane remains.

\par\medskip\noindent\emph{Magnetic Bertotti--Robinson background.}\quad
Finally, the vanishing-horizon limit $z_3\to z_2$ removes the finite timelike rod.  The metric reduces to
\begin{equation}
\begin{aligned}[b]
 \dif s^2={}&\left(1+\frac{\mu_1\mu_4}{\rho^2}\right)
 \bigg[-\frac{\rho^2}{\mu_1}\,\dif t^2
 +\frac{\rho^2}{\mu_4}\,\dif\phi^2\\
 &\qquad+\frac{k^2\rho^2\mu_1\mu_4}{R_{11}R_{44}R_{14}}
 (\dif\rho^2+\dif z^2)\bigg]
 +\frac{\mu_1\mu_4}{\rho^2(1+\mu_1\mu_4/\rho^2)^2}\,\dif\varphi^2,
\end{aligned}
\end{equation}
\begin{equation}
 A=\frac{\sqrt{3}\mu_1\mu_4}{2(\rho^2+\mu_1\mu_4)}\,\dif\varphi.
\end{equation}
Introduce coordinates
\begin{equation}
\rho=\tfrac12 z_{41}\sinh 2u\sin\Theta,\qquad z=\tfrac12(z_1+z_4+z_{41}\cosh 2u\cos\Theta),
\end{equation}
and set $t=k\tau/\sqrt{2z_{41}}$, $\phi=k\chi/\sqrt{2z_{41}}$, $\varphi=k\Phi$. The metric and field become
\begin{gather}
 \dif s^2=k^2(-\cosh^2u\,\dif\tau^2+\dif u^2
 +\sinh^2u\,\dif\chi^2)
 +\tfrac14 k^2(\dif\Theta^2+\sin^2\Theta\,\dif\Phi^2),
 \label{eq:standard-br}\\
 F=\frac{\sqrt{3}k}{4}\sin\Theta\,
 \dif\Theta\wedge\dif\Phi.
\end{gather}
This is the magnetic Bertotti--Robinson universe for regular periods $\Delta\phi=2\pi k/\sqrt{2z_{41}}$ and $\Delta\varphi=2\pi k$.

\subsection{Magnetisation along the two-sphere azimuth}\label{sec:transverse-static}
\subsubsection{Construction}
\begin{figure}[htbp]
\centering
\begin{tikzpicture}[x=1.15cm,y=.85cm,font=\small]
\tikzset{positive/.style={line width=2.2pt},negative/.style={line width=2.2pt,dashed}}
\foreach \x/\i in {1.8/1,3.45/2,5.1/3,6.75/4}{
 \draw[gray!65,densely dotted] (\x,-0.35)--(\x,3.45);
 \node[below] at (\x,-0.35) {$z_{\i}$};
}
\foreach \y/\n in {3/t,1.9/\phi,0.8/\varphi}{
 \node[left] at (-0.2,\y) {$\n$};
 \draw[gray!65,thin] (0,\y)--(8.55,\y);
}
\draw[positive,<-] (0,3)--(1.8,3);
\node[above=3pt] at (0.9,3) {$+\frac12$};
\draw[positive] (5.1,3)--(6.75,3);
\node[above=3pt] at (5.925,3) {$+\frac12$};
\draw[negative,<-] (0,1.9)--(1.8,1.9);
\node[above=3pt] at (0.9,1.9) {$-\frac12$};
\draw[positive] (3.45,1.9)--(5.1,1.9);
\node[above=3pt] at (4.275,1.9) {$+\frac12$};
\draw[positive,->] (6.75,1.9)--(8.55,1.9);
\node[above=3pt] at (7.65,1.9) {$+\frac12$};
\draw[positive,<-] (0,0.8)--(3.45,0.8);
\node[above=3pt] at (1.725,0.8) {$+\frac12$};
\draw[->] (0,-0.35)--(8.75,-0.35) node[right] {$z$};
\end{tikzpicture}
\caption{Transverse static vacuum seed. Solid and dashed thick segments denote line densities $+1/2$ and $-1/2$, respectively; thin segments have zero density. Arrows indicate semi-infinite rods. Rod lengths are schematic.}
\label{fig:transverse-seed}
\end{figure}
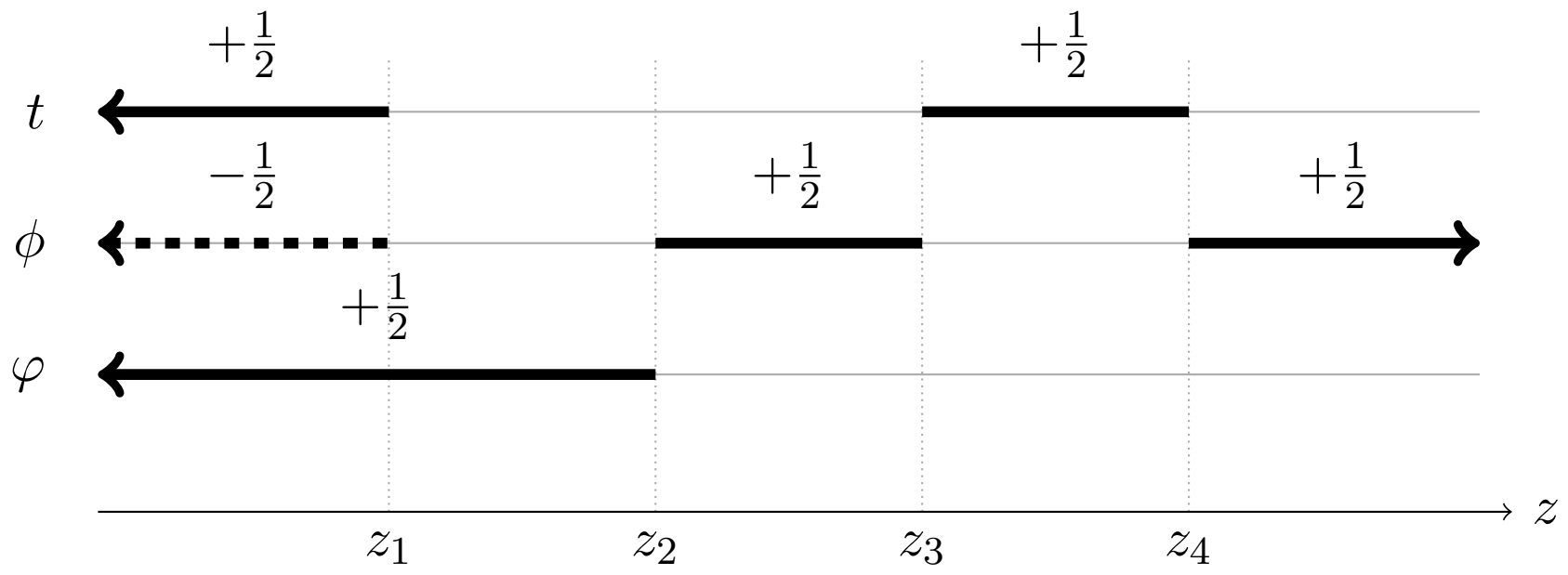

For the second construction, the vacuum seed is
\begin{gather}
 \dif s_0^2=-\frac{\rho^2\mu_3}{\mu_1\mu_4}\,\dif t^2
 +\frac{\mu_1\mu_2\mu_4}{\rho^2\mu_3}\,\dif\phi^2
 +\frac{\rho^2}{\mu_2}\,\dif\varphi^2
 +f_0(\dif\rho^2+\dif z^2),\\
 f_0=\frac{k^2\rho^2\mu_1\mu_2\mu_4 R_{13}^2R_{23}R_{34}^2}
 {\mu_3 R_{12}R_{14}^2R_{24}R_{11}R_{22}R_{33}R_{44}}.
\end{gather}
The Killing matrix satisfies $\det G_0=-\rho^2$. The signed line densities are shown in Fig.~\ref{fig:transverse-seed}.
Applying the Harrison map along $\phi$ gives
\begin{gather}
 \dif s^2=\Lambda\left[
 -\frac{\rho^2\mu_3}{\mu_1\mu_4}\,\dif t^2
 +\frac{\rho^2}{\mu_2}\,\dif\varphi^2
 +f_0(\dif\rho^2+\dif z^2)\right]
 +\frac{\mu_1\mu_2\mu_4}{\rho^2\mu_3\Lambda^2}\,\dif\phi^2,\\
 A=\frac{\sqrt{3}B\mu_1\mu_2\mu_4}
 {2\rho^2\mu_3\Lambda}\,\dif\phi,\qquad
 \Lambda=1+B^2\frac{\mu_1\mu_2\mu_4}{\rho^2\mu_3}.
\end{gather}

The leading seed coefficients have the same asymptotic form as in the first construction, with the two angular directions interchanged. We again select $B=1$ for homogeneous product asymptotics.

The physical rod sequence is $\phi\,|\,\varphi\,|\,\phi\,|\,t\,|\,\phi$, with horizon $(z_3,z_4)$.
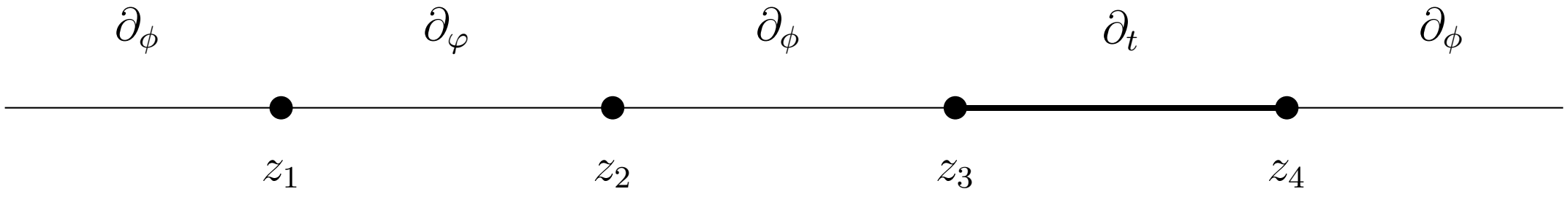
\begin{figure}[htbp]\centering
\setlength{\unitlength}{1mm}
\begin{picture}(145,24)
\put(2,10){\line(1,0){141}}
\linethickness{1.5pt}\put(88,10){\line(1,0){30}}
\multiput(27,10)(30,0){2}{\circle*{2}}
\multiput(88,10)(30,0){2}{\circle*{2}}
\put(27,4){\makebox(0,0){$z_1$}}\put(57,4){\makebox(0,0){$z_2$}}
\put(88,4){\makebox(0,0){$z_3$}}\put(118,4){\makebox(0,0){$z_4$}}
\put(14,17){\makebox(0,0){$\partial_\phi$}}\put(42,17){\makebox(0,0){$\partial_\varphi$}}
\put(72,17){\makebox(0,0){$\partial_\phi$}}\put(103,17){\makebox(0,0){$\partial_t$}}\put(132,17){\makebox(0,0){$\partial_\phi$}}
\end{picture}
\caption{Rod structure of the transverse static black ring. The thick segment denotes the horizon.}
\end{figure}
\subsubsection{Rod structure and balance}
The leading Weyl expansions in the elementary-flatness formula give
\begin{equation}
K_{\phi,-}^2=K_{\phi,+}^2=k^{-2},\qquad K_{\phi,M}^2=\frac{z_{41}^2z_{42}}{k^2z_{31}^2z_{32}},\qquad K_{\varphi}^2=\frac{2z_{21}z_{41}^2}{k^2z_{31}^2}.
\end{equation}

Choosing the regular periods on the exterior axes,
\begin{equation}
 \Delta\phi=2\pi k,\qquad
 \Delta\varphi=\frac{2\pi k z_{31}}{z_{41}\sqrt{2z_{21}}},
\end{equation}
leaves a conical membrane on $(z_2,z_3)$ with tension
\begin{equation}
\mathcal T=\frac{1}{4G_5}\left(1-\frac{z_{41}}{z_{31}}\sqrt{\frac{z_{42}}{z_{32}}}\right)<0.
\end{equation}
Balance would require
\begin{equation}
z_{41}^2z_{42}=z_{31}^2z_{32},
\end{equation}
which is impossible for strictly ordered points. For $\rho>0$, all Weyl functions and $\Lambda$ are positive. The metric is smooth there and $g^{tt}<0$, so $t$ is a time function. The conical membrane is retained; smoothness at its attachment is not assumed.
\subsubsection{Physical properties}
The horizon lies between two $\phi$ axes and has topology
$S^1\times S^2$, with a conical defect at the pole adjoining
the finite magnetic rod. The induced metric on the horizon is
\begin{equation}
 \dif s_H^2=
 \frac{k^2z_{43}^2\Lambda_H(z-z_1)}
 {4z_{41}^2z_{42}(z-z_3)(z_4-z)}\,\dif z^2
 +\frac{(z-z_3)(z_4-z)}
 {(z-z_1)(z-z_2)\Lambda_H^2}\,\dif\phi^2
 +2\Lambda_H(z-z_2)\,\dif\varphi^2,
\end{equation}
where
\begin{equation}
 \Lambda_H=1+\frac{(z-z_3)(z_4-z)}
 {(z-z_1)(z-z_2)}.
\end{equation}
The product of the three metric coefficients is $k^2z_{43}^2/(2z_{41}^2z_{42})$.
To display the horizon two-sphere in a standard polar coordinate, set
\begin{equation}
 z=z_3+\frac{z_{43}}{2}(1-\cos\theta),\qquad 0\leq\theta\leq\pi.
\end{equation}
The induced metric becomes
\begin{equation}
 \dif s_H^2=\frac{k^2z_{43}^2\Lambda_H(z-z_1)}{4z_{41}^2z_{42}}\,\dif\theta^2
 +\frac{z_{43}^2\sin^2\theta}{4(z-z_1)(z-z_2)\Lambda_H^2}\,\dif\phi^2+2\Lambda_H(z-z_2)\,\dif\varphi^2.
\label{eq:transverse-horizon-polar}
\end{equation}
The proper circumference of the ring circle is
\begin{equation}
 \mathcal C_\varphi(\theta)=\Delta\varphi\sqrt{2\Lambda_H(z-z_2)}.
\end{equation}
At the same rod data and fixed angular period, the vacuum seed has
$g_{\varphi\varphi}^{(0)H}=2(z-z_2)$, so the Harrison field changes the squared ring-circle radius by the factor $\Lambda_H(z)$ along the horizon. This compares the magnetised horizon with its generating vacuum seed; the latter is singular and is not a regular vacuum black ring.
The surface gravity and horizon area are given by
\begin{equation}
 \kappa=\frac{\sqrt{2}z_{41}\sqrt{z_{42}}}{kz_{43}},
 \qquad
 \mathcal A_H=\frac{kz_{43}^2\Delta\phi\Delta\varphi}
 {\sqrt{2}z_{41}\sqrt{z_{42}}}.
\end{equation}
The horizon Komar mass is given by
\begin{equation}
 M_H=\frac{3z_{43}\Delta\phi\Delta\varphi}{16\pi G_5}
 =\frac{3\pi k^2z_{31}z_{43}}
 {4G_5z_{41}\sqrt{2z_{21}}},
\end{equation}
where the exterior-axis periods have been used in
the second equality.
Both angular momenta and the electric charge vanish.
The temperature and entropy are $\kappa/(2\pi)$
and $\mathcal A_H/(4G_5)$, respectively.

The potential approaches $\sqrt3/2$ on the left semi-infinite magnetic axis and zero on the right. With the regular magnetic period, the background flux is
\begin{equation}
\left|\int_{S^2_\infty}F\right|=\sqrt3\pi k.
\end{equation} On the horizon the potential vanishes at both poles, so the horizon two-sphere flux is zero although the local Maxwell field is nonzero.

In the spherical Weyl coordinates used above, the seed transverse coefficient satisfies $f_0\sim k^2(1+x)/(8R^2)$. For $B=1$, writing $\widehat\phi=\phi/k$, the leading fields are
\begin{gather}
 \dif s^2\sim r^2(-\dif t^2+\dif\varphi^2)
 +\frac{k^2}{r^2}\,\dif r^2
 +\frac{k^2}{4}(\dif\Theta^2+\sin^2\Theta\,\dif\widehat\phi^2),\\
 F\sim\frac{\sqrt{3}k}{4}\sin\Theta\,
 \dif\Theta\wedge\dif\widehat\phi.
\end{gather}
The radii and flux agree with those of the first construction at equal $k$. The regular magnetic period $\Delta\phi=2\pi k$ makes the sphere smooth; the remaining angular identification need not coincide between the two solutions.
The uniform polar estimates and asymptotic geodesic bounds of the first static family apply here with the angular directions interchanged.
\subsubsection{Limiting geometries}

\par\medskip\noindent\emph{Static vacuum black ring.}\quad
The limit $z_1\to-\infty$ at fixed remaining points, with $t=\bar t/\sqrt{2z_{21}}$, $\phi=\sqrt{2z_{21}}\bar\phi$ and $k^2/(2z_{21})\to1$, gives the reflected static vacuum ring with Killing matrix
\begin{equation}
G=\operatorname{diag}(-\mu_3/\mu_4,\mu_2\mu_4/\mu_3,\rho^2/\mu_2).
\end{equation}
The limiting transverse coefficient is
\begin{equation}
f=\frac{\mu_2\mu_4 R_{23}R_{34}^2}{\mu_3 R_{22}R_{33}R_{44}R_{24}}.
\end{equation}
The Maxwell field vanishes in this limit.
Reflecting the Weyl coordinate, $\widetilde z=-z$, and taking the ordered endpoints to be $-z_4,-z_3,-z_2$, the metric takes the form (\ref{eq:static-vacuum-standard}) with
\begin{equation}
\ell^2=(z_{42}+z_{32})/2,\qquad \mu=z_{43}/(z_{42}+z_{32}),\qquad z_0=-(z_3+z_4)/2.
\end{equation}
The coordinate map is the one above with $z$ replaced by $\widetilde z$. The transverse coefficient approaches $1/(2\sqrt{\rho^2+z^2})$ at infinity. The angular periods of the asymptotically flat ring are chosen to be $2\pi$ in the limiting coordinates; the finite axis retains a conical excess. The scaling of $k$ is a condition on the vacuum degeneration only.

\par\medskip\noindent\emph{Spherical black hole in magnetic Bertotti--Robinson spacetime.}\quad
The limit $z_2\to z_3$ removes the intermediate magnetic rod and gives a spherical horizon. The remaining Killing matrix before magnetisation is
\begin{equation}
G_0=\operatorname{diag}\left(-\frac{\rho^2\mu_3}{\mu_1\mu_4},\frac{\mu_1\mu_4}{\rho^2},\frac{\rho^2}{\mu_3}\right),
\end{equation}
with transverse coefficient
\begin{equation}
f_0=\frac{k^2\rho^2\mu_1\mu_4 R_{13}R_{34}}{R_{14}^2R_{11}R_{33}R_{44}}.
\end{equation}
The Harrison transformation acts on the second component. Interchanging $\phi$ and $\varphi$ and relabelling the surviving turning points identifies the resulting metric and Maxwell field with the spherical limit of the first family, for arbitrary $k$. The regular periods are
\begin{equation}
\Delta\phi=2\pi k,\qquad \Delta\varphi=\frac{2\pi k\sqrt{z_{31}/2}}{z_{41}}.
\end{equation}
These periods refer to the limiting geometry rather than an arbitrary quotient inherited from the ring.
The spherical vacuum limit follows from the first family by the same relabelling and angular interchange: take $z_1\to-\infty$, $k^2/(2z_{31})\to1$, $t=\bar t/\sqrt{2z_{31}}$ and $\phi=\sqrt{2z_{31}}\,\bar\phi$. Equation (\ref{eq:static-spherical-vacuum}) is recovered with $r_H^2=2z_{43}$ and regular periods $\Delta\bar\phi=\Delta\varphi=2\pi$.

\par\medskip\noindent\emph{Magnetic Bertotti--Robinson background.}\quad
With the regular magnetic choice $B=1$, taking $z_4\to z_3$ gives $f_0=k^2\rho^2/(4R_1R_2R_{12})$ and $\Lambda=1+\mu_1\mu_2/\rho^2$. Introduce prolate coordinates by
\begin{equation}
\rho=\tfrac12 z_{21}\sqrt{(x^2-1)(1-y^2)},\qquad z=\tfrac12(z_1+z_2+z_{21}xy).
\end{equation}
Then $\mu_1=\tfrac12 z_{21}(x-1)(1-y)$ and $\mu_2=\tfrac12 z_{21}(x+1)(1-y)$. With $x=\cosh 2u$, $y=\cos\Theta$, $t=k\tau/\sqrt{2z_{21}}$, $\varphi=k\chi/\sqrt{2z_{21}}$ and $\phi=k\Phi$, the metric and field reduce to (\ref{eq:standard-br}) and its Maxwell field. The regular periods are $\Delta\phi=2\pi k$ and $\Delta\varphi=2\pi k/\sqrt{2z_{21}}$. As before, these angular periods refer to the limiting geometry.

\section{Figueras black ring}
\subsection{Construction}
To introduce rotation on the two-sphere, we start with the vacuum seed (\ref{eq:seed}). Following the inverse-scattering prescription of Pomeransky~\cite{Pomeransky}, we first remove two solitons at $z_2$ and $z_3$ with trivial BZ vectors $(0,1,0)$ and $(1,0,0)$, respectively. The resulting intermediate matrix is
\begin{equation}
S=\operatorname{diag}\left(\frac{\mu_2\mu_3}{\mu_1},-\frac{\mu_2\mu_3}{\mu_4},\frac{\mu_1\mu_4}{\rho^2}\right).
\end{equation}
With $\bar\mu_1=-\rho^2/\mu_1$, its generating matrix is
\begin{equation}
\Psi(\lambda)=\operatorname{diag}\left(\frac{(\mu_2-\lambda)(\mu_3-\lambda)}{\mu_1-\lambda},-\frac{(\mu_2-\lambda)(\mu_3-\lambda)}{\mu_4-\lambda},-\frac{\mu_4-\lambda}{\bar\mu_1-\lambda}\right).
\end{equation}
We then reinsert the two solitons with BZ vectors $(C_2,1,0)$ and $(1,C_3,0)$, respectively. Cancelling the common spectral poles gives
\begin{equation}
m_2=(C_2(\mu_1-\mu_2),-(\mu_4-\mu_2),0)^T,\qquad m_3=(\mu_1-\mu_3,-C_3(\mu_4-\mu_3),0)^T.
\end{equation}
Define $\Gamma_{ij}=m_i^TSm_j/R_{ij}$ and $L_i=Sm_i/\mu_i$, and let $L$ be the matrix whose columns are $L_i$. The dressed metric is determined by
\begin{equation}
G=S-L\Gamma^{-1}L^T,\qquad f=f_0\frac{\det\Gamma}{\det\Gamma|_{C_2=C_3=0}}.
\end{equation}
Applying the magnetic Harrison transformation along $\partial_\varphi$ gives the Einstein--Maxwell solution
\begin{gather}
\dif s^2=\Lambda\left[G_{tt}\,\dif t^2+2G_{t\phi}\,\dif t\,\dif\phi+G_{\phi\phi}\,\dif\phi^2+f(\dif\rho^2+\dif z^2)\right]
+\frac{\mu_1\mu_4}{\rho^2\Lambda^2}\,\dif\varphi^2,\label{eq:figueras-explicit}\\
A=\frac{\sqrt3 B\mu_1\mu_4}{2(\rho^2+B^2\mu_1\mu_4)}\,\dif\varphi,\qquad
\Lambda=1+B^2\frac{\mu_1\mu_4}{\rho^2}.
\end{gather}
The static solution is recovered at $C_2=C_3=0$ for arbitrary $k$ and $B$.
For the following regularity analysis we choose $B=1$ and retain the canonical Killing coordinates and parameters of the construction.
\subsection{Rod structure and balance}
In the canonical Killing basis of the construction, the finite-axis generators are $\partial_\phi+\alpha_i\partial_t$, where
\begin{equation}
\alpha_L=-\frac{z_{32}C_2}{z_{42}-z_{43}C_2C_3},\qquad
\alpha_R=\frac{z_{32}C_3}{z_{21}C_2C_3-z_{31}}.
\end{equation}
Equality of the two directions requires
\begin{equation}
z_{43}C_2C_3^2-(z_{21}C_2^2+z_{42})C_3+z_{31}C_2=0.
\end{equation}
This condition is independent of equality of the conical periods.

\par\medskip\noindent\emph{Balance.}\quad
On the symmetric branch $z_{43}=z_{21}$, the rod-direction condition factors as $(C_3-C_2)[z_{21}C_2C_3-z_{31}]=0$. The branch continuous at zero rotation is therefore
\begin{equation} z_{43}=z_{21},\qquad C_3=C_2.\end{equation}
We restrict the regularity and causality analysis to $C_2^2<1$. Its common direction is $\ell=\partial_\phi+\alpha\partial_t$, where $\alpha=-z_{32}C_2/(z_{31}-z_{21}C_2^2)$.

The conical periods follow from the identity $G_{tt}\det\Gamma=T\det K$, where
\begin{equation}
K_{ij}=-\frac{U_iU_j+V_iV_j}{R_{ij}},\qquad
U_i=\frac{\rho\sqrt{T}A_i}{\mu_i},\quad V_i=\sqrt{-P}B_i.
\end{equation}
Here $T=S_{tt}$, $P=S_{\phi\phi}$ and $A_i,B_i$ are the stationary components of $m_i$. Its determinant is
\begin{equation}
\det K=\frac{(U_2V_3-U_3V_2)^2}{R_{22}R_{33}} -\frac{\rho^2(\mu_2-\mu_3)^2(U_2U_3+V_2V_3)^2}{R_{22}R_{33}R_{23}^2}.
\end{equation}
On each open finite rod the second term is subleading on the nondegenerate branch. Denote by $\mathcal Q_L$ and $\mathcal Q_R$ the ratios of the leading term of $\det K$ at zero rotation to that at nonzero rotation on the left and right finite rods, respectively. Then
\begin{equation}
\mathcal Q_L=\mathcal Q_R=\left(1-\frac{z_{21}C_2^2}{z_{31}}\right)^{-2}.
\end{equation}
On the left rod $\mu_1\to0$, whereas on the right rod $\mu_1,\mu_2,\mu_3=O(\rho^2)$. The static squared conical coefficient on both rods is $2z_{31}z_{41}/(k^2z_{21})$. The finite-axis period follows from this coefficient and the ratio above. On either exterior magnetic axis the Gram determinant ratio tends to $(1-z_{21}^2C_2^2/z_{31}^2)^2$. This follows from the leading BZ columns, using $R_{ij}\sim\mu_i\mu_j$ on the left axis and $R_{ij}\sim\rho^2$ on the right axis. The regular periods are therefore
\begin{equation}
\Delta\phi'=\frac{2\pi k\sqrt{z_{21}}}{\sqrt{2z_{31}z_{41}}}\left(1-\frac{z_{21}C_2^2}{z_{31}}\right),\qquad
\Delta\varphi=2\pi k\left(1-\frac{z_{21}^2C_2^2}{z_{31}^2}\right).
\end{equation}
Here $t'=t-\alpha\phi$, $\phi'=\phi$, and the identification is at fixed $t'$. Both pairs of axes are thus simultaneously regular.

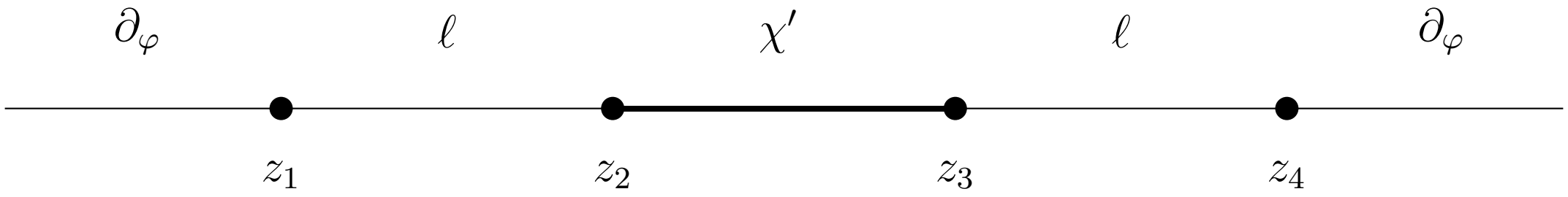
\begin{figure}[htbp]
\centering
\setlength{\unitlength}{1mm}
\begin{picture}(145,24)
\put(2,10){\line(1,0){141}}
\linethickness{1.5pt}\put(57,10){\line(1,0){31}}
\multiput(27,10)(30,0){2}{\circle*{2}}
\multiput(88,10)(30,0){2}{\circle*{2}}
\put(27,4){\makebox(0,0){$z_1$}}\put(57,4){\makebox(0,0){$z_2$}}
\put(88,4){\makebox(0,0){$z_3$}}\put(118,4){\makebox(0,0){$z_4$}}
\put(14,17){\makebox(0,0){$\partial_\varphi$}}\put(42,17){\makebox(0,0){$\ell$}}
\put(72,17){\makebox(0,0){$\chi'$}}\put(103,17){\makebox(0,0){$\ell$}}\put(132,17){\makebox(0,0){$\partial_\varphi$}}
\end{picture}
\caption{Rod directions on the symmetric branch. Here $\ell=\partial_{\phi'}$ and $\chi'=\partial_{t'}+\Omega'\partial_{\phi'}$. The thick segment denotes the horizon.}
\end{figure}

\par\medskip\noindent\emph{Local extension.}\quad\label{sec:fig-regularity}
On the symmetric balanced branch, introduce $\rho=2\sqrt{uv}$ and $z-z_i=u-v$ near each turning point. The local Weyl expansions are those of Sec.~2.1.2. The determinant identity \eqref{eq:fig-gram-det} shows that the regularised determinants $v\det\Gamma$, $u(u+v)\det\Gamma$, $(u+v)v^{-3}\det\Gamma$ and $u^{-3}\det\widehat\Gamma$ are analytic and strictly negative at $z_1,z_2,z_3,z_4$, respectively. Here $\widehat\Gamma$ uses both BZ columns divided by $v$. At the exterior corners nondegeneracy follows from $z_{31}^2-z_{21}^2C_2^2>0$; at the horizon poles the first determinant term is strictly negative and the second nonpositive. The same powers occur at zero rotation, giving positive analytic $(u+v)\Lambda f$. Substitution in the dressing formula cancels the stationary poles; at $z_1$ the common factor $u$ cancels the pole of $\Lambda$.

In the axis-adapted frame at the exterior corners and the corotating frame at the horizon poles, the rod kernel identities now give the factors
\[
\begin{array}{c|cccc}
 &-g_{tt}&g_{t\phi}&g_{\phi\phi}&g_{\varphi\varphi}\\ \hline
 z_1&1&v&v&u\\
 z_2&v&uv&u&1\\
 z_3&u&uv&v&1\\
 z_4&1&u&u&v
\end{array}
\]
with analytic coefficients in the indicated local frames. The canonical determinant $-4uv$ ensures nondegeneracy after extraction of the vanishing factors. The magnetic angular coefficient and Maxwell potential are unchanged from those of the longitudinal static ring. The matching conditions of Sec.~2.1.2 then give smooth Cartesian extensions at the exterior corners and local Kruskal extensions at the horizon poles.

\subsection{Physical properties}

\par\medskip\noindent\emph{Horizon geometry.}\quad
For the general common-rod-direction branch, let $\alpha=\alpha_L=\alpha_R$ and use the adapted coordinates $t'=t-\alpha\phi$, $\phi'=\phi$. On the open horizon define
\begin{equation}
D(z)=z_{32}^2(z-z_1)(z_4-z) +[z_{21}C_2(z_3-z)-z_{43}C_3(z-z_2)]^2.
\end{equation}
The stationary coefficients satisfy $G_{t\phi}^H=-\Omega G_{\phi\phi}^H$ and $G_{tt}^H=\Omega^2G_{\phi\phi}^H$, where
\begin{equation}
G_{\phi\phi}^H=\frac{2z_{32}^2(z-z_2)(z-z_1)(z_3-z)}{D(z)},\qquad
\Omega=\frac{z_{43}C_3+z_{21}C_2}{z_{32}}.
\end{equation}
Introducing a polar coordinate on the horizon two-sphere,
\[
 z=z_2+\frac{z_{32}}2(1-\cos\theta),\qquad 0\leq\theta\leq\pi,
\]
we obtain the induced metric
\begin{equation}
\begin{aligned}
\dif s_H^2={}&\frac{k^2D(z)}{4z_{31}z_{42}(z-z_1)(z_4-z)}\,\dif\theta^2\\
&+\frac{z_{32}^4z_{41}\sin^2\theta}{2D(z)}(1-\alpha\Omega)^2\,\dif\phi'^2
+\frac{(z_4-z)(z-z_1)}{z_{41}^2}\,\dif\varphi^2.
\end{aligned}
\end{equation}
Here the Harrison map acts along the ring circle. The generating vacuum seed has $g_{\varphi\varphi}^{(0)H}=(z_4-z)/(z-z_1)$, and $\Lambda_H^{\rm F}=1+(z_4-z)/(z-z_1)=z_{41}/(z-z_1)$. Thus, at fixed seed data,
\begin{equation}
 \frac{g_{\varphi\varphi}^H}{g_{\varphi\varphi}^{(0)H}}
 =(\Lambda_H^{\rm F})^{-2}=\frac{(z-z_1)^2}{z_{41}^2}.
\end{equation}
The reference metric is the singular vacuum seed, not the vacuum Figueras ring.
On the symmetric branch, the normalised ring circumference is the same as for the longitudinal static ring. At fixed turning points, rotation on the two-sphere affects the other intrinsic metric coefficients but not this profile. The absolute circumference depends also on the angular period.
For $1-\alpha\Omega>0$, the horizon generator has angular velocity $\Omega'=\Omega/(1-\alpha\Omega)$. Integration of the constant horizon volume density and the canonical horizon identity give
\begin{equation}
\kappa'=\frac{\sqrt{2z_{31}z_{41}z_{42}}}{kz_{32}(1-\alpha\Omega)},\qquad
\mathcal A_H=\frac{kz_{32}^2(1-\alpha\Omega)\Delta\phi'\Delta\varphi}{\sqrt{2z_{31}z_{41}z_{42}}}.
\end{equation}
These expressions apply on the common-rod-direction branch and do not require conical balance. On the symmetric branch they reduce to
\begin{equation}
\kappa'=\frac{\sqrt{2}z_{31}\sqrt{z_{41}}}{kz_{32}}\frac{z_{31}-z_{21}C_2^2}{z_{31}+z_{21}C_2^2},\qquad
\mathcal A_H=\frac{kz_{32}^2\Delta\phi'\Delta\varphi}{\sqrt{2}z_{31}\sqrt{z_{41}}}\frac{z_{31}+z_{21}C_2^2}{z_{31}-z_{21}C_2^2}.
\end{equation}
The temperature and entropy are $\kappa'/(2\pi)$ and $\mathcal A_H/(4G_5)$.

\par\medskip\noindent\emph{Horizon Komar charges.}\quad
The spectral evaluation uses the first coefficient $W$ of the vacuum generating matrix normalised at large spectral parameter, $\Psi=I+W/\lambda+O(\lambda^{-2})$. The vacuum linear system gives
\begin{equation}
 \partial_z W=-\rho G_{,\rho}G^{-1}.
\end{equation}
For the two-soliton stationary block, the dressing residues give $W=W_0+L\Gamma^{-1}M^T$, where $M$ has columns $m_i$ and $L$ has columns $Sm_i/\mu_i$. The diagonal seed coefficient is
\begin{equation}
 W_0=\operatorname{diag}(\mu_1-\mu_2-\mu_3-2z,\mu_4-\mu_2-\mu_3-2z).
\end{equation}
Under the adapted coordinate transformation with $\mathsf A=\left(\begin{smallmatrix}1&\alpha\\0&1\end{smallmatrix}\right)$, the potential transforms as $W'=\mathsf A^TW\mathsf A^{-T}$. Symmetry of the stationary block and its canonical determinant then give
\begin{equation}
 J_\phi=\frac{\Delta\varphi(\Delta\phi')^2}{32\pi^2G_5}[W'_{\phi t}]_{z_2}^{z_3}.
\end{equation}
With the common axial-direction condition imposed, the endpoint difference yields
\begin{equation}
 J_\phi=\frac{\Delta\varphi(\Delta\phi')^2}{16\pi^2G_5}
 \frac{C_2z_{32}^2(z_{31}z_{42}-z_{21}z_{43}C_2^2C_3^2)}
 {(z_{42}-z_{43}C_2C_3)^2(z_{31}-z_{21}C_2C_3)}.
\end{equation}
On the symmetric branch this reduces to
\begin{equation}
J_\phi=\frac{\Delta\varphi(\Delta\phi')^2 C_2z_{32}^2(z_{31}+z_{21}C_2^2)}{16\pi^2G_5(z_{31}-z_{21}C_2^2)^2}.
\end{equation}

The corresponding horizon Komar mass is
\begin{equation}
 M_H=\frac{3z_{32}\Delta\varphi\Delta\phi'}{16\pi G_5}
 \frac{z_{31}z_{42}-z_{21}z_{43}C_2^2C_3^2}{(z_{42}-z_{43}C_2C_3)(z_{31}-z_{21}C_2C_3)}.
\end{equation}
On the symmetric branch the mass becomes
\begin{equation}
M_H=\frac{3z_{32}\Delta\phi'\Delta\varphi}{16\pi G_5}\frac{z_{31}+z_{21}C_2^2}{z_{31}-z_{21}C_2^2}.
\end{equation}
The other angular momentum and electric charge vanish. 

\par\medskip\noindent\emph{Horizon topology and magnetic flux.}\quad
The polar coefficients at the two horizon endpoints agree with the common finite-axis period. The magnetic circle remains nonzero at both endpoints, consistently with the ring topology. The potential difference between the exterior magnetic axes gives the magnetic flux magnitude $\sqrt3\Delta\varphi/2$. With the regular period this is $\sqrt3\pi k(1-z_{21}^2C_2^2/z_{31}^2)$. The pullback of $F$ to the natural horizon two-sphere at fixed $\varphi$ vanishes identically. Thus the magnetic dipole charge is zero.

\par\medskip\noindent\emph{Asymptotic geometry.}\quad
In the coordinates of Sec.~2, $R=\sqrt{\rho^2+z^2}=r^2/2$ and $x=z/R=\cos2\theta$. At fixed interior angle the leading matrix of BZ columns is
\begin{equation}
M=(1-x)\begin{pmatrix}-z_{21}C_2&-z_{31}\\-z_{31}&-z_{21}C_2\end{pmatrix}.
\end{equation}
With $J=\operatorname{diag}(1,-1)$, $\Gamma=M^TJM/(2R)+O(R^{-2})$. The leading Killing coefficients are unchanged by rotation, since $JM(M^TJM)^{-1}M^TJ=J$. The same leading expansion holds at the polar endpoints after extracting the common factors: $\mu_i-\mu_j=(1-x)z_{ij}[1+O(R^{-1})]$ and $R_{ij}=2R^2(1-x)[1+O(R^{-1})]$. The rescaled BZ matrix has nonzero limiting determinant $-(z_{31}^2-z_{21}^2C_2^2)$ on the branch $C_2^2<1$. The Gram determinant ratio tends uniformly to $(1-z_{21}^2C_2^2/z_{31}^2)^2$. The leading magnetic metric, with $\Theta=2\theta$ and $\widehat\varphi=2\pi\varphi/\Delta\varphi$, is
\begin{equation}
\dif s^2\sim r^2(-\dif t^2+\dif\phi^2)+k^2\left(1-\frac{z_{21}^2C_2^2}{z_{31}^2}\right)^2\left[\frac{\dif r^2}{r^2}+\frac14(\dif\Theta^2+\sin^2\Theta\,\dif\widehat\varphi^2)\right].
\end{equation}
The leading Maxwell field is
\begin{equation}
 F\sim\frac{\sqrt3 k}{4}\left(1-\frac{z_{21}^2C_2^2}{z_{31}^2}\right)\sin\Theta\,\dif\Theta\wedge\dif\widehat\varphi.
\end{equation} With the regular magnetic period the local geometry is $\mathrm{AdS}_3\times S^2$, with radii $k(1-z_{21}^2C_2^2/z_{31}^2)$ and half this value, respectively. For $C_2^2<1$, the axis-adapted periodic generator is asymptotically spacelike.  

Extracting the common polar factor $1-x$ from the BZ columns gives an analytic rescaled Gram matrix with an invertible limit. The stationary block divided by $R$ is analytic and vanishes at $x=-1$, as follows from $\operatorname{diag}(\mu_i)\Gamma\operatorname{diag}(\mu_i)=M^TSM$ there. Its factor $1+x$ cancels the apparent pole of $\Lambda$. The transverse dressing ratio is analytic with the limiting value given above. The asymptotic regularity and geodesic properties then follow as in Sec.~2.1.

\par\medskip\noindent\emph{Exterior regularity and causality.}\quad
To establish regularity in the open exterior, write the stationary intermediate block as $\operatorname{diag}(T,P)$ and the two stationary BZ columns as $(A_2,B_2)^T,(A_3,B_3)^T$. Then
\begin{equation}
\label{eq:fig-gram-det}\det\Gamma=\frac{TP(A_2B_3-B_2A_3)^2}{R_{22}R_{33}} -\frac{\rho^2(\mu_2-\mu_3)^2(TA_2A_3+PB_2B_3)^2}{R_{22}R_{33}R_{23}^2}.
\end{equation}
Here $T>0$, $P<0$. The first squared factor is nonzero for $C_2^2<1$, since
\begin{equation}
B_2A_3-A_2B_3=(\mu_3-\mu_1)(\mu_4-\mu_2) -C_2^2(\mu_2-\mu_1)(\mu_4-\mu_3)>0.
\end{equation}
Thus $\det\Gamma<0$ throughout the open exterior. In the axis-adapted time coordinate $t'=t-\alpha\phi$, $g^{t't'}=-\mu_1\mu_4G(\ell,\ell)/\rho^4$ in the vacuum metric. On the symmetric branch, positivity of $G(\ell,\ell)$ follows by setting $\lambda=C_2^2$, $0\leq\lambda<1$, and normalising the Weyl functions by $\mu_1$, so that their ratios are $(1,b,c,e)$, with $b=1+s$, $c=b+\delta$, $e=c+s+d$. The symmetric rod condition implies $s,\delta,d>0$ off axis and $\rho^2/\mu_1^2=\mathcal P/Q$, where $\mathcal P=dbce$ and $Q=sce-(s+d)b>0$. Put $\lambda=j/(1+j)$, $j\geq0$. Without loss of generality, take $C_2\geq0$, since reversal of the rotational orientation leaves the causality condition unchanged. After removing common positive scales, the stationary intermediate matrix and BZ columns are
\[
 S=bc\operatorname{diag}(1,-1/e),\qquad
 M=-\begin{pmatrix}\sqrt\lambda(b-1)&c-1\\e-b&\sqrt\lambda(e-c)\end{pmatrix}.
\]
To determine the sign of $g^{t't'}$, set $R^*_{ij}=\mathcal P+Qa_i a_j$, where $a_2=b$ and $a_3=c$, and define
\begin{equation*}
 U=\begin{pmatrix}
 \sqrt{j}(b-1)&\sqrt{1+j}(c-1)\\
 \sqrt{1+j}(e-b)&\sqrt{j}(e-c)
 \end{pmatrix},\qquad
 K_{ij}=\frac{(U^T\operatorname{diag}(e,-1)U)_{ij}}{R^*_{ij}}.
\end{equation*}
Introduce
\begin{gather*}
 \beta=(c-b)R^*_{23},\qquad h=c(b-1)(bQ+\mathcal P)+(1+j)\beta,\\
 v=U^T\begin{pmatrix}h\\\sqrt{j(1+j)}\,\beta\end{pmatrix}.
\end{gather*}
The determinant and numerator polynomials are
\begin{gather*}
 D_*=R^*_{22}R^*_{33}(R^*_{23})^2,\qquad \mathcal D=D_*\det K,\\
 \mathcal N=\mathcal P[h^2-ej(1+j)\beta^2]\mathcal D
 -eD_*v^T\operatorname{adj}(K)v.
\end{gather*}
The sign of $g^{t't'}$ is that of $\mathcal N/\mathcal D$, with $\mathcal D<0$ by the Gram determinant identity. Polynomial division gives $\mathcal N=Qb^4c^4e\mathcal W$, where $\mathcal W$ is a nonzero polynomial in $\mathbb Z[s,\delta,d,j]$ with nonnegative coefficients. Hence $\mathcal N>0$ for $j>0$, while the static case follows directly. In the magnetised metric we therefore have
\begin{equation}
 g^{t't'}=-\frac{\mu_1\mu_4}{\rho^4\Lambda}G(\ell,\ell)<0
 \qquad (\rho>0,\quad C_2^2<1).
\end{equation}
Since the angular identification is taken at fixed $t'$, the latter is a global time function and the open exterior is stably causal.

On either exterior magnetic axis the corresponding sign reduces, with $p=2|z-z_i|>0$, $i=1,4$, $L=z_{31}$, $H=L-z_{21}\lambda$ and $\mathcal A=L^2-z_{21}^2\lambda$, to positivity of
\begin{equation*}
 (1-\lambda)\mathcal A p^2+4\mathcal A^2
 +2[\mathcal A(2H-z_{32}\lambda)+z_{21}^2z_{32}\lambda(1-\lambda)]p.
\end{equation*}
All terms are positive in the stated range. Thus the adapted time is temporal on the open magnetic axes as well. On the regular finite nonmagnetic axes, elementary flatness and the canonical determinant give $G_{t't'}<0$, and $g^{t't'}$ tends to $1/(\Lambda G_{t't'})<0$.

\subsection{Limiting geometries}

\par\medskip\noindent\emph{Static limit.}\quad
Setting $C_2=C_3=0$ gives the longitudinal static ring of Sec.~2 with the same $k^2$. \par\medskip\noindent\emph{Spherical black hole in magnetic Bertotti--Robinson spacetime.}\quad
To obtain a spherical limit at fixed $z_{21}$, we take $z_4\to z_3$ before imposing conical equilibrium. The second BZ vector becomes purely temporal. Eliminating the second pole gives
\begin{equation}
\begin{aligned}[b]
\dif s^2={}&\Lambda\biggl\{-\frac{\rho^2\mu_2}{\mu_1\mu_3}\,\dif t^2-\mu_2\,\dif\phi^2
 +\frac{R_{22}}{\mu_2 H}\left[\frac{C_2\rho^2(\mu_1-\mu_2)}{\mu_1}\,\dif t+R_{23}\,\dif\phi\right]^2\\
&\qquad+\frac{k^2\rho^2 R_{12}H}{8\mu_2 R_1R_2R_3R_{13}^2R_{23}}(\dif\rho^2+\dif z^2)\biggr\}
+\frac{\mu_1\mu_3}{\rho^2\Lambda^2}\,\dif\varphi^2,\end{aligned}
\end{equation}
\begin{equation}
A=\frac{\sqrt3}{2}\frac{B\mu_1\mu_3}{\rho^2\Lambda}\,\dif\varphi,
\end{equation}
where
\begin{equation}
H=R_{23}^2+\frac{C_2^2\rho^2\mu_3(\mu_1-\mu_2)^2}{\mu_1},\qquad
\Lambda=1+B^2\frac{\mu_1\mu_3}{\rho^2}.
\end{equation}
Denote the coordinates and BZ parameter of Appendix~\ref{app:spherical} by a subscript A. The correspondence is
\begin{equation}
 t=t_{\rm A},\qquad \phi=\phi_{\rm A},\qquad
 \varphi=\varphi_{\rm A},\qquad
 C_{\rm A}=-\frac{z_{21}}{z_{32}}C_2.
\end{equation}
The Weyl identity $\mu_j-\mu_i=2z_{ji}\mu_i\mu_j/R_{ij}$ gives $H/R_{23}^2=H_{\rm A}/R_{12}^2$, with the same $k^2$. For $B=1$, the regular periods are $\Delta\varphi=2\pi k$ and $\Delta\phi'=2\pi kz_{21}/(\sqrt{2z_{21}}z_{31})$, imposed at fixed adapted time $t'=t+C_2\phi$. These are the periods of the limiting geometry rather than those inherited from the ring. The horizon has spherical topology. Its physical properties are given in Appendix~\ref{app:spherical}.

\par\medskip\noindent\emph{Vacuum limit.}\quad
As in the static case, send $z_1$ to $-\infty$ with the other turning points fixed. The Harrison factor tends to unity and the Maxwell field vanishes locally. In the rescaled vacuum coordinates $T=\sqrt{2z_{21}}t$, $\Phi=\varphi/\sqrt{2z_{21}}$, the intermediate matrix becomes
\begin{equation}
 S\longrightarrow\operatorname{diag}\left(\frac{\mu_2\mu_3}{\rho^2},-\frac{\mu_2\mu_3}{\mu_4},\mu_4\right).
\end{equation}
Taking the limit with $\sqrt{2z_{21}}C_2$ and $C_3/\sqrt{2z_{21}}$ held fixed, the limiting BZ vectors agree with those of the vacuum construction in Ref.~\cite{HongThesis}, with BZ parameters
\begin{equation}
 b_1=-\lim_{z_1\to-\infty}\frac{\sqrt{2z_{21}}C_2}{2z_{42}},\qquad
 b_2=-\lim_{z_1\to-\infty}\frac{2z_{43}C_3}{\sqrt{2z_{21}}}.
\end{equation}
Introduce the factorised parameters of the Figueras ring in the representation of Chen, Hong and Teo~\cite{ChenHongTeo2011}:
\begin{equation}
\mu=\frac{2z_{42}b_1^2-b_1b_2}{2z_{42}b_1^2+b_1b_2},\quad 
\nu=\frac{2z_{42}b_1^2-b_1b_2}{2+2z_{42}b_1^2-b_1b_2},\quad
\kappa^2=\frac{z_{42}+z_{43}}2,\quad z_0=\frac{z_2+z_3}2.
\end{equation}
The common rod-direction condition is $b_1b_2(1+2z_{42}b_1^2-b_1b_2)=2z_{43}b_1^2$, which implies $(\mu-\nu)/(1-\mu\nu)=z_{32}/(z_{42}+z_{43})$. The Weyl-coordinate transformation is
\begin{align}
\rho^2&=\frac{4\kappa^4(1-x^2)(y^2-1)F(x)F(y)}{(1-\mu\nu)^2(x-y)^4},\\
z-z_0&=\frac{\kappa^2(1-xy)[2+(\mu+\nu)(x+y)+2\mu\nu xy]}{(1-\mu\nu)(x-y)^2},
\end{align}
where $F(\xi)=(1+\mu\xi)(1+\nu\xi)$. The factorised Figueras metric in this parametrisation is
\begin{equation}
\begin{aligned}[b]
\dif s^2={}&-\frac{H(y,x)}{H(x,y)}\left[\dif t'-\kappa\sqrt{\frac{2\mu\nu}{1-\mu\nu}}\frac{(\mu+\nu)(1-x^2)y}{H(y,x)}\,\dif\phi\right]^2\\
&\quad+\frac{2\kappa^2H(x,y)}{(1-\mu\nu)(x-y)^2}\biggl[\frac{(y^2-1)F(x)}{H(x,y)}\,\dif\varphi^2+\frac{(1-x^2)F(y)}{H(y,x)}\,\dif\phi^2\\
&\qquad +(1-\mu)(1-\nu)\left(\frac{\dif x^2}{(1-x^2)F(x)}+\frac{\dif y^2}{(y^2-1)F(y)}\right)\biggr],
\end{aligned}
\end{equation}
where $H(x,y)=1+(\mu+\nu)x+\mu\nu x^2y^2$. The coordinate domain is $-1\leq x\leq1$, $-1/\mu\leq y\leq-1$, with $0\leq\nu<\mu<1$. The vacuum coordinates are related by $t'=T-2z_{32}b_1\phi/(1-b_1b_2)$, up to reversal of the rotational orientation, and $k^2/(2z_{21})\to(1-b_1b_2)^{-2}$. The limiting seed and BZ vectors are those of the vacuum construction; the transverse normalisation ensures asymptotic flatness. The angular identifications are imposed at fixed $t'$. The vacuum limit is taken before imposing $z_{43}=z_{21}$. As in the ordinary Figueras black ring, rotation on the two-sphere alone does not remove the conical singularity in the vacuum limit.
On the vacuum horizon $y=-1/\mu$, the above metric gives
\[
 g_{\varphi\varphi}^H=\frac{2\kappa^2(1-\mu^2)}{1-\mu\nu}\frac{1+\nu x}{1+\mu x}.
\]
For $0\leq\nu<\mu<1$ this is strictly decreasing in $x$, since the derivative of the last factor is $(\nu-\mu)/(1+\mu x)^2$. The ratio of the larger to the smaller polar circumference is $\sqrt{(1-\nu)(1+\mu)/[(1+\nu)(1-\mu)]}>1$. This contrasts with the equal polar circumferences and interior maximum of the symmetric balanced magnetic branch. The comparison concerns the shape of the circumference profile, not a limit taken within the balanced branch.

\section{Emparan--Reall black ring}
\subsection{Construction}
\begin{figure}[htbp]
\centering
\begin{tikzpicture}[x=1.15cm,y=0.85cm,font=\small]
\tikzset{positive/.style={line width=2.2pt},negative/.style={line width=2.2pt,dashed}}
\draw[gray!65,densely dotted] (1.8,-0.35) -- (1.8,3.45);
\node[below] at (1.8,-0.35) {$z_1$};
\draw[gray!65,densely dotted] (3.45,-0.35) -- (3.45,3.45);
\node[below] at (3.45,-0.35) {$z_2$};
\draw[gray!65,densely dotted] (5.1,-0.35) -- (5.1,3.45);
\node[below] at (5.1,-0.35) {$z_3$};
\draw[gray!65,densely dotted] (6.749999999999999,-0.35) -- (6.749999999999999,3.45);
\node[below] at (6.749999999999999,-0.35) {$z_4$};
\draw[gray!65,densely dotted] (8.4,-0.35) -- (8.4,3.45);
\node[below] at (8.4,-0.35) {$z_5$};
\node[left] at (-0.2,3) {$ t $};
\draw[gray!65,thin] (0,3) -- (10.200000000000001,3);
\draw[positive,<-] (0,3) -- (1.8,3);
\node[above=3pt] at (0.9,3) {$ +\frac12 $};
\draw[positive,-] (5.1,3) -- (8.4,3);
\node[above=3pt] at (6.75,3) {$ +\frac12 $};
\node[left] at (-0.2,0.8) {$ \varphi $};
\draw[gray!65,thin] (0,0.8) -- (10.200000000000001,0.8);
\draw[positive,<-] (0,0.8) -- (3.45,0.8);
\node[above=3pt] at (1.725,0.8) {$ +\frac12 $};
\draw[negative,-] (5.1,0.8) -- (6.749999999999999,0.8);
\node[above=3pt] at (5.924999999999999,0.8) {$ -\frac12 $};
\node[left] at (-0.2,1.9) {$ \phi $};
\draw[gray!65,thin] (0,1.9) -- (10.200000000000001,1.9);
\draw[negative,<-] (0,1.9) -- (1.8,1.9);
\node[above=3pt] at (0.9,1.9) {$ -\frac12 $};
\draw[positive,-] (3.45,1.9) -- (6.749999999999999,1.9);
\node[above=3pt] at (5.1,1.9) {$ +\frac12 $};
\draw[positive,->] (8.4,1.9) -- (10.200000000000001,1.9);
\node[above=3pt] at (9.3,1.9) {$ +\frac12 $};
\draw[->] (0,-0.35) -- (10.4,-0.35) node[right] {$z$};
\end{tikzpicture}
\caption{Singular vacuum seed for the Emparan--Reall black ring. The conventions are those of Fig.~\ref{fig:static-seed}. The finite negative-density $\varphi$ rod lies between $z_3$ and $z_4$; $z_3$ is the turning point to be removed by the one-soliton dressing.}
\label{fig:er-seed}
\end{figure}
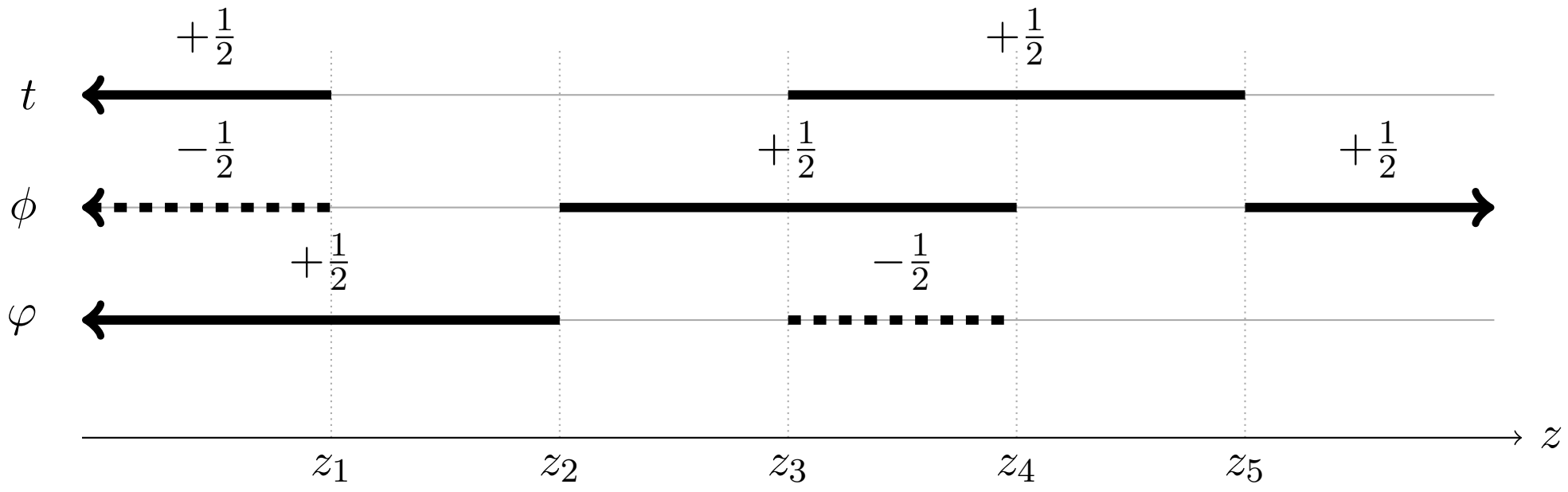

We now introduce a fifth turning point, with $z_1<\cdots<z_5$, and retain the Weyl functions and Killing-coordinate order of Sec.~2. The vacuum seed is
\[G_0=\operatorname{diag}\left(-\frac{\rho^2\mu_3}{\mu_1\mu_5},\frac{\mu_1\mu_2\mu_5}{\rho^2\mu_4},\frac{\rho^2\mu_4}{\mu_2\mu_3}\right).\]
The line-source densities are shown in Fig.~\ref{fig:er-seed}.
Remove a soliton at $z_3$ with trivial BZ vector $(0,0,1)$. The intermediate matrix and its generating matrix are
\begin{equation}
S=\operatorname{diag}\left(-\frac{\rho^2\mu_3}{\mu_1\mu_5},\frac{\mu_1\mu_2\mu_5}{\rho^2\mu_4},-\frac{\mu_3\mu_4}{\mu_2}\right),
\end{equation}
\begin{equation}
\Psi(\lambda)=\operatorname{diag}\left(\frac{(\bar\mu_1-\lambda)(\mu_3-\lambda)}{\mu_5-\lambda},
-\frac{(\mu_2-\lambda)(\mu_5-\lambda)}{(\bar\mu_1-\lambda)(\mu_4-\lambda)},
-\frac{(\mu_3-\lambda)(\mu_4-\lambda)}{\mu_2-\lambda}\right).
\end{equation}
Here $\bar\mu_1=-\rho^2/\mu_1$. Reinsert the soliton with BZ vector $(C,0,1)$. Cancelling the common spectral pole gives the stationary BZ column $m$ in the order $(t,\varphi)$. Writing the corresponding intermediate block as $S=\operatorname{diag}(T,P)$, we have
\begin{equation*}
T=-\frac{\rho^2\mu_3}{\mu_1\mu_5},\quad P=-\frac{\mu_3\mu_4}{\mu_2},\quad
m=\left(\frac{C(\mu_5-\mu_3)}{\rho^2/\mu_1+\mu_3},\frac{\mu_2-\mu_3}{\mu_4-\mu_3}\right)^T.
\end{equation*}
\begin{equation}G=S-\frac{\rho^2+\mu_3^2}{\mu_3^2}\frac{Smm^TS}{m^TSm}.\end{equation}
The denominator is negative off axis. The magnetic coefficient $g_0=\mu_1\mu_2\mu_5/(\rho^2\mu_4)$ is unchanged. We apply the Harrison transformation (\ref{eq:common-harrison}) along $\partial_\phi$, retaining arbitrary $B$, so that $\Lambda=1+B^2g_0$.

The seed and dressed transverse coefficients are
\begin{equation}
f_0=\frac{k^2\rho^2\mu_1\mu_2\mu_5}{\mu_4}
\frac{R_{13}R_{14}R_{24}^2R_{34}R_{35}R_{45}}
{R_{12}R_{15}^2R_{23}R_{25}\prod_{i=1}^5R_{ii}},\qquad f=f_0\left(1+\frac{Tm_t^2}{Pm_\varphi^2}\right).
\end{equation}
The resulting Einstein--Maxwell solution is
\begin{equation}
\begin{aligned}[b]
\dif s^2={}&\Lambda\biggl\{-\frac{\rho^2\mu_3}{\mu_1\mu_5}\,\dif t^2
-\frac{\mu_3\mu_4}{\mu_2}\,\dif\varphi^2+\frac{R_{33}}{\mu_3 H_{\rm E}}
\left[\frac{\rho^2 C(\mu_5-\mu_3)}{\mu_5 R_{13}}\,\dif t
+\frac{\mu_4(\mu_2-\mu_3)}{\mu_2(\mu_4-\mu_3)}\,\dif\varphi\right]^2\\
&\qquad+f_0\frac{H_{\rm E}\mu_2(\mu_4-\mu_3)^2}{\mu_4(\mu_2-\mu_3)^2}
(\dif\rho^2+\dif z^2)\biggr\}
+\frac{\mu_1\mu_2\mu_5}{\rho^2\mu_4\Lambda^2}\,\dif\phi^2,
\end{aligned}
\end{equation}
\begin{equation}
A=\frac{\sqrt{3}B\mu_1\mu_2\mu_5}{2\rho^2\mu_4\Lambda}\,\dif\phi,
\end{equation}
where
\begin{equation}
H_{\rm E}=\frac{\rho^2\mu_1 C^2(\mu_5-\mu_3)^2}{\mu_5 R_{13}^2}
+\frac{\mu_4(\mu_2-\mu_3)^2}{\mu_2(\mu_4-\mu_3)^2}.
\end{equation}
Here $\Lambda=1+B^2\mu_1\mu_2\mu_5/(\rho^2\mu_4)$. For the rod and physical-property analysis below we take the regular magnetic specialisation $B=1$.
\subsection{Rod structure and balance}
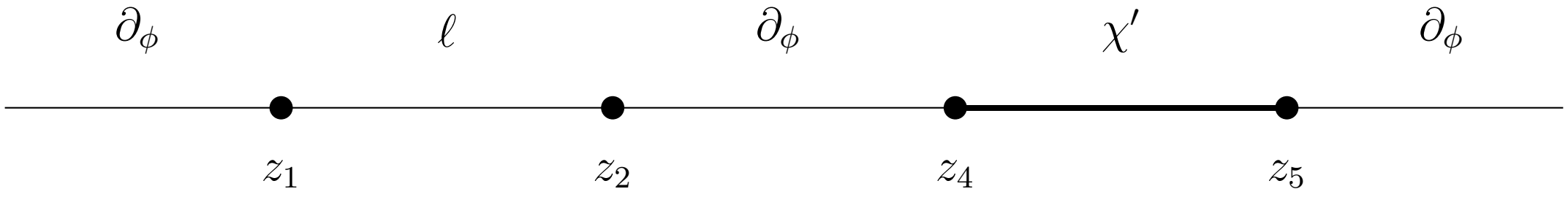
\begin{figure}[htbp]
\centering
\setlength{\unitlength}{1mm}
\begin{picture}(145,24)
\put(2,10){\line(1,0){141}}
\linethickness{1.5pt}\put(88,10){\line(1,0){30}}
\multiput(27,10)(30,0){2}{\circle*{2}}
\multiput(88,10)(30,0){2}{\circle*{2}}
\put(27,4){\makebox(0,0){$z_1$}}\put(57,4){\makebox(0,0){$z_2$}}
\put(88,4){\makebox(0,0){$z_4$}}\put(118,4){\makebox(0,0){$z_5$}}
\put(14,17){\makebox(0,0){$\partial_\phi$}}\put(42,17){\makebox(0,0){$\ell$}}
\put(72,17){\makebox(0,0){$\partial_\phi$}}\put(103,17){\makebox(0,0){$\chi'$}}\put(132,17){\makebox(0,0){$\partial_\phi$}}
\end{picture}
\caption{Rod structure of the Emparan--Reall ring. The thick segment denotes the horizon.}
\label{fig:er-rods}
\end{figure}

The condition for removal of the auxiliary turning point is
\begin{equation} C^2=\frac{z_{31}z_{32}}{z_{43}z_{53}}.\end{equation}
The rod structure after removal of the auxiliary point $z_3$ is shown in Fig.~\ref{fig:er-rods}. In the coordinates $t'=t+\varphi/C$, $\varphi'=\varphi$, the finite spacelike rod has direction $\ell=\partial_{\varphi'}=\partial_\varphi-C^{-1}\partial_t$. The horizon direction is $\chi'=\partial_{t'}+\Omega'\partial_{\varphi'}$, where $\Omega'=Cz_{43}/z_{42}$. In the original coordinates it is proportional to $\chi=\partial_t+\Omega\partial_\varphi$, with $\Omega=Cz_{43}/z_{32}$.

The horizon is bounded by rods of the same direction $\partial_\phi$, giving the ring topology $S^1\times S^2$. The finite $\ell$ rod permits the ring circle to contract in the exterior.
The magnetic-axis period is $2\pi\lim_{\rho\to0}\sqrt{\rho^2\Lambda^3 f/g_0}$. On an ordinary magnetic axis $\Lambda\to1$, whereas on the negative-density axis the Harrison factor is essential. The two semi-infinite periods equal $2\pi k$. Equality of the middle and outer magnetic-axis periods requires
\begin{equation}
z_{32}z_{51}^2z_{52}=z_{31}z_{41}z_{42}^2.
\end{equation}
The finite ring-circle period, in coordinates $t'=t+\varphi/C,\varphi'=\varphi$, is
\[\Delta\varphi'=2\pi\sqrt{\frac{k^2z_{31}z_{41}}{2z_{21}z_{51}^2}}.\]

\par\medskip\noindent\emph{Balance.}\quad
The conical condition can be solved for the position of the auxiliary point:
\begin{equation}
 z_{32}=\frac{z_{21}z_{41}z_{42}^2}{z_{51}^2z_{52}-z_{41}z_{42}^2}.
\end{equation}
For fixed $z_1,z_2,z_4,z_5$, this lies strictly between zero and $z_{42}$. The causality condition $z_{31}z_{32}>z_{43}z_{53}$ must be imposed separately. Alternatively, at fixed $z_1,z_2,z_3,z_4$, the balance equation has a unique root $z_5>z_4$, since its left-hand side increases strictly and is smaller than its right-hand side at $z_5=z_4$. This root satisfies $C^2>1$ if and only if $z_{43}^3<z_{31}z_{32}^2$. 

\par\medskip\noindent\emph{Local extension.}\quad
Put $h=\rho^2$, $w=z-z_3$, $s=\mu_3$, $s'=-h/s$, $V=h/(\mu_1\mu_5)$ and $W=\mu_4/\mu_2$. The reciprocal BZ ratio is
\begin{equation}
j(s)=\frac{(h/\mu_1+s)(\mu_2-s)}{C(\mu_5-s)(\mu_4-s)}.
\end{equation}
The quadratic relation $s^2+2ws-h=0$ and the phantom-point condition give $j(s)j(s')=-V/W$. The denominator of $j$ is nonzero near the phantom point. Reduction modulo the quadratic yields $j=j_0(h,w)+sj_1(h,w)$ with analytic coefficients, $j_0=h\widehat j_0$ and
\[
j_1(0,0)=-\frac{z_{31}}{2Cz_{43}z_{53}}\ne0.
\]
The factor $h$ follows by evaluating the root $s=0$ on $h=0$. Direct substitution in the dressing formula gives
\begin{equation}
 G_{tt}=-V(j_0/j_1-2w),\qquad G_{t\varphi}=V/j_1,\qquad
 G_{\varphi\varphi}=\frac{h\mu_4\widehat j_0}{\mu_2j_1}.
\end{equation}
All three components are analytic; the determinant of the stationary block is $-h/g_0$, finite and negative at the phantom point. Write $K$ for the stationary block and $g_0=hL$, with $L$ positive and analytic. The canonical determinant gives $\det K=-1/L$. Substitution into the vacuum Weyl quadratures shows that the axial contribution cancels the $-1/\rho$ term in the radial equation, leaving analytic right-hand sides. Hence $f$ extends analytically with a positive value at the auxiliary point. Magnetisation preserves this regularity.

At the phantom point both the magnetic coefficient and potential contain the polar factor $h$. Elementary flatness then gives a smooth Cartesian extension.

At the genuine endpoints, use $\rho^2=4uv$, $z=z_i+u-v$ as in Sec.~2.1.2. The local Weyl expansions show that $m^TSm$, after extraction of the respective factors $1$, $v^{-1}$, $uv$ and $uv$ at $z_1,z_2,z_4,z_5$, is analytic and strictly negative: the two contributions $Tm_t^2$ and $Pm_\varphi^2$ have the same sign. In the rank-one dressing formula the apparent stationary poles cancel. At $z_1$ the common factor $u$ cancels the pole of $\Lambda$, and at $z_4$ the dressing ratio cancels the factor $u$ in $f_0$. Thus $(u+v)\Lambda f$ is positive and analytic at each endpoint.

In the axis-adapted frame at the exterior corners and the corotating frame at the horizon poles, the rod kernel identities give the following factors in the complete metric:
\begin{equation*}
\begin{array}{c|cccc}
 &-g_{tt}&g_{t\varphi}&g_{\varphi\varphi}&g_{\phi\phi}\\ \hline
 z_1&1&v&v&u\\
 z_2&1&u&u&v\\
 z_4&v&v&1&u\\
 z_5&u&u&1&v
\end{array}
\end{equation*}
The canonical determinant $-4uv$ ensures nondegeneracy after extraction of the collapsing factors. The potential, after subtraction of its constant axis value at $z_1$, has the same polar factor as the magnetic angular coefficient at each endpoint. The matching conditions of Sec.~2.1.2 give smooth Cartesian extensions at the exterior corners and local Kruskal extensions at the horizon poles on the balanced branch.

\subsection{Physical properties}

\par\medskip\noindent\emph{Horizon geometry.}\quad
On the open horizon the stationary block is analytic in $\rho^2$ and has a rank-one positive semidefinite limit. Its kernel is $\chi$. In a corotating frame the determinant identity gives quadratic temporal degeneration, with positive coefficient when the spatial eigenvalue is positive. The surface gravity is obtained from the ratio of the leading temporal and transverse coefficients. 

In the coordinates $t'=t+\varphi/C$, $\varphi'=\varphi$, the horizon generator with unit $t'$ component is
\begin{equation}
 \chi'=\partial_{t'}+\Omega'\partial_{\varphi'},\qquad
 \Omega'=\frac{\Omega}{1+\Omega/C}
 =\frac{Cz_{43}}{z_{42}}.
\end{equation}
The corresponding surface gravity is $\kappa'=\kappa/(1+\Omega/C)$, where $\kappa$ refers to $\chi$. Equation~\eqref{eq:common-horizon}, applied in the adapted frame, gives
\begin{equation}
 \mathcal A_H=\frac{z_{54}\Delta\phi\,\Delta\varphi'}{\kappa'}.
\end{equation}
The surface gravity can be evaluated directly on the horizon. Writing $h=\rho^2$, one has $\mu_i=h/[2(z-z_i)]+O(h^2)$ for $i=1,\ldots,4$, and $\mu_5=2(z_5-z)+O(h)$. Writing $m_t,m_\varphi$ for the stationary BZ components, the rank-one formula gives the exact cancellation
\begin{equation}
 f g_0 G_{\varphi\varphi}=f_0\left(\frac{\mu_1\mu_5}{\mu_3}-\frac{\mu_2\mu_3}{\mu_4}\frac{m_t^2}{m_\varphi^2}\right).
\end{equation}
The second term vanishes on the open horizon. Substitution of the leading Weyl functions gives $f_H g_0^H G_{\varphi\varphi}^H=k^2z_{53}z_{54}/(2z_{51}^2z_{52})$. Rescaling the generator as above gives
\begin{equation}
 \kappa'^2=\frac{z_{32}^2}{z_{42}^2}
 \frac{2z_{51}^2z_{52}}{k^2z_{53}z_{54}}.
\end{equation}
The surface gravity is thus constant on the horizon, and its area is
\begin{equation}
 \mathcal A_H=\frac{z_{42}z_{54}}{z_{32}z_{51}}
 \sqrt{\frac{k^2z_{53}z_{54}}{2z_{52}}}\,\Delta\phi\,\Delta\varphi'.
\end{equation}
The intrinsic metric on the open horizon is diagonal in $(z,\phi,\varphi')$. Define the horizon limits
\begin{equation}
\Lambda_H=1+\frac{(z-z_4)(z_5-z)}{(z-z_1)(z-z_2)},\qquad
H_{\rm E}^H=\frac{C^2(z_5-z)}{z-z_1}+\frac{z_{32}^2(z-z_4)}{z_{43}^2(z-z_2)}.
\end{equation}
Introducing the polar coordinate
\[
 z=z_4+\frac{z_{54}}2(1-\cos\theta),\qquad 0\leq\theta\leq\pi,
\]
the induced metric is
\begin{equation}
\begin{aligned}
\dif s_H^2={}&\frac{k^2z_{53}z_{54}z_{43}^2\Lambda_H H_{\rm E}^H(z-z_1)(z-z_2)}{4z_{51}^2z_{52}z_{32}^2(z-z_3)}\,\dif\theta^2\\
&+\frac{z_{54}^2\sin^2\theta}{4(z-z_1)(z-z_2)\Lambda_H^2}\,\dif\phi^2
+\frac{2\Lambda_H z_{42}^2(z-z_3)}{z_{43}^2H_{\rm E}^H}\,\dif\varphi'^2.
\end{aligned}
\end{equation}
The magnetising direction is $\partial_\phi$. Its norm in the generating vacuum seed is $g_{\phi\phi}^{(0)H}=(z-z_4)(z_5-z)/[(z-z_1)(z-z_2)]$, so the displayed coefficient gives the direct horizon comparison
\begin{equation}
 \frac{g_{\phi\phi}^H}{g_{\phi\phi}^{(0)H}}=\Lambda_H^{-2}.
\end{equation}
Here the comparison is made at fixed rod data with the singular seed, not with the vacuum limit below.
In the original horizon coordinates $(z,\phi,\varphi')$, the product of the three intrinsic metric coefficients is $k^2z_{42}^2z_{53}z_{54}/(2z_{32}^2z_{51}^2z_{52})$, in agreement with the surface gravity and area above.

The temperature and entropy are $\kappa'/(2\pi)$ and $\mathcal A_H/(4G_5)$, respectively. As in the transverse static ring, the magnetic Killing direction lies in the horizon two-sphere. Since $g_0$ vanishes at both poles, the potential $A_\phi$ takes the same value there. Hence the flux through this two-sphere is zero, although the pullback of $F$ need not vanish pointwise. The asymptotic magnetic flux has magnitude $\sqrt{3}\Delta\phi/2$ for $B=1$.

\par\medskip\noindent\emph{Horizon Komar charges.}\quad
For the Emparan--Reall ring, the original-frame integral is $z_{32}/C$. Under $t'=t+\varphi/C$, the determinant identity gives the adapted-frame integral $z_{42}z_{52}/(Cz_{32})$. The horizon angular momentum is thus
\begin{equation}
 J_{\varphi}=\frac{\Delta\phi(\Delta\varphi')^2}{16\pi^2G_5}
 \frac{z_{42}z_{52}}{Cz_{32}}.
\end{equation}
On the balanced branch, substitution of the regular periods and the balance condition gives
\begin{equation}
 J_{\varphi}=\frac{\pi k^3z_{52}^2}{4G_5Cz_{21}z_{42}}.
\end{equation}
The other angular momentum and electric charge vanish. The horizon mass is
\begin{equation}
 M_H=\frac{3\Delta\phi\Delta\varphi'}{16\pi G_5}\frac{z_{42}z_{53}}{z_{32}}.
\end{equation}
On the balanced branch this becomes
\begin{equation}
 M_H=\frac{3\pi k^2z_{53}}{4G_5}\sqrt{\frac{z_{52}}{2z_{21}z_{32}}}.
\end{equation}

\par\medskip\noindent\emph{Effect of the magnetic background on rotation.}\quad
To compare with the vacuum ring, normalise the periodic coordinate by $\widehat\varphi=2\pi\varphi'/\Delta\varphi'$. Its angular velocity is $\widehat\Omega_\varphi=2\pi\Omega'/\Delta\varphi'$. The ratio to the surface gravity is independent of a constant rescaling of time. Substitution of the axis quantities and the horizon quantities derived above gives
\begin{equation}
 \frac{\widehat\Omega_\varphi^2}{\kappa'^2}=\frac{z_{21}z_{43}z_{54}}{z_{32}z_{41}z_{52}}.
\end{equation}
On the balanced branch this becomes
\begin{equation}
 \frac{\widehat\Omega_\varphi^2}{\kappa'^2}=
 \frac{z_{54}^2}{z_{42}z_{52}}
 \left[1+\frac{z_{52}(z_{51}+z_{41})}{z_{41}^2}\right].
\end{equation}
The first factor is the value in the balanced vacuum limit $z_1\to-\infty$. At fixed $z_{42}$ and $z_{52}$, the magnetic deformation increases this ratio. This comparison is made at fixed rod separations in the axis-adapted Killing frame, rather than at fixed intrinsic horizon geometry or conserved angular momentum.

\par\medskip\noindent\emph{Asymptotic geometry.}\quad
The leading seed potentials coincide with those of the transverse static ring. In the coordinates of Sec.~2.1, $m_t=O((1-x)/R)$ and $m_\varphi=-z_{32}/z_{43}+O(R^{-1})$. The ratio $Tm_t^2/(Pm_\varphi^2)$ is $R^{-2}(1-x^2)$ times an analytic function, so the rank-one dressing preserves the common polar factors and $f/f_0=1+O((1-x^2)/R^2)$. For $B=1$, the leading metric and Maxwell field are therefore those of the first static ring with $\phi$ and $\varphi$ interchanged. The local radii are $k$ and $k/2$, and the regular magnetic period is $2\pi k$. The periodic generator is asymptotically spacelike for $C^2>1$. The uniform polar regularity and geodesic estimates of Sec.~2.1 apply.

\par\medskip\noindent\emph{Exterior regularity and causality.}\quad
For $\rho>0$, the dressing denominator $m^TSm$ is strictly negative and the Harrison factor is positive. The metric is analytic and nondegenerate there. In the adapted coordinates $t'=t+\varphi/C$, the canonical determinant gives
\begin{equation}
 g^{t't'}=-\frac{\mu_1\mu_2\mu_5}{\rho^4\mu_4\Lambda}G(\ell,\ell),
\end{equation}
where $\ell=\partial_\varphi-C^{-1}\partial_t$. We show that $G(\ell,\ell)>0$ for
\begin{equation}
 C^2=\frac{z_{31}z_{32}}{z_{43}z_{53}}>1.
\end{equation}
Set $(A,b,1,D,E)=(\mu_1,\mu_2,\mu_3,\mu_4,\mu_5)/\mu_3$ and $q=\rho^2/\mu_3^2$, so that $0<A<b<1<D<E$ and $q>0$. The phantom condition gives
\begin{equation}
 C^2=\frac{(1-A)(1-b)(q+A)(q+b)DE}{Ab(D-1)(E-1)(q+D)(q+E)}.
\end{equation}
Define
\begin{equation}
 X=\frac{qb(D-1)(E-1)}{DE(q+A)(1-b)},\qquad
 Y=\frac{(1-A)(q+b)DE}{b(q+D)(q+E)}.
\end{equation}
The dressed stationary block gives
\begin{equation}
 G(\ell,\ell)=\frac{\rho^2\mu_4}{\mu_2\mu_3(1+XY)}\mathcal F,
 \qquad \mathcal F=(1+X)^2-\frac{X(Y-1)^2}{qY}.
\end{equation}
For $Y\geq1$, the bounds $Y<1+q/b$ and $X<b/(1-b)$ give
\[
 \mathcal F>(1+X)^2-X/b>X(1+X)>0.
\]
For $Y<1$, we have $1-Y<A+(1-A)q/(q+E)$. The phantom condition gives $X/(qY)=b/(C^2ADE)$, so $A^2X/(qY)<A$. Moreover, $(1-A)q^2/[Y(q+E)^2]=bq(q+D)/[DE(q+b)(q+E)]<1$. Consequently,
\[
 \sqrt{\frac{X}{qY}}(1-Y)<\sqrt A+\sqrt{(1-A)X}\leq\sqrt{1+X},
\]
where the last inequality follows from Cauchy--Schwarz. Hence $\mathcal F>X(1+X)>0$ also in this case. Thus $g^{t't'}<0$ throughout the open exterior for $C^2>1$. Since the angular identifications are imposed at fixed $t'$, the open exterior is stably causal independently of conical balance.

The magnetic-axis limits are strictly positive: on the left semi-infinite axis this follows from $\mu_1\mu_2<C^2\mu_4\mu_5$; on the middle axis the limiting norm is positive on either side of $z_3$ and at $z_3$ equals $2z_{32}z_{43}(1/z_{31}+1/z_{32}+1/z_{43}+1/z_{53})$ in the vacuum metric. On the right semi-infinite axis the subtracted term in $\mathcal F$ is less than $C^{-2}+X<1+X$. The time function extends to regular polar axes subject to the local extension conditions in Sec.~4.2.
\subsection{Limiting geometries}

\par\medskip\noindent\emph{Static limit.}\quad
At fixed $z_1,z_2,z_3,z_5$, taking $z_4\to z_3$ removes the rotation and gives the transverse static ring of Sec.~\ref{sec:transverse-static}, after relabelling the surviving fifth point. The balance condition cannot survive this limit for a finite horizon rod.

\par\medskip\noindent\emph{Spherical black hole in magnetic Bertotti--Robinson spacetime.}\quad
The finite magnetic axis disappears when $z_2,z_3,z_4$ coalesce. Keeping $C$ finite requires $z_{32}/z_{43}\to C^2z_{52}/z_{21}$. Relabel the surviving points as $z_1,z_2,z_3$. The limiting BZ vector in the $(t,\varphi)$ sector is proportional to $(\mu_3(\mu_1-\mu_2),CR_{23})^T$. This follows from $\mu_j-\mu_i=2z_{ji}\mu_i\mu_j/R_{ij}$. The resulting metric is
\begin{equation}
\begin{aligned}[b]
\dif s^2={}&\Lambda\biggl\{-\frac{\rho^2\mu_2}{\mu_1\mu_3}\,\dif t^2-\mu_2\,\dif\varphi^2
+\frac{R_{22}}{\mu_2 H}\left[\frac{\rho^2(\mu_1-\mu_2)}{\mu_1}\,\dif t+CR_{23}\,\dif\varphi\right]^2\\
&\qquad+\frac{k^2\rho^2R_{12}H}{8C^2\mu_2 R_1R_2R_3R_{13}^2R_{23}}(\dif\rho^2+\dif z^2)\biggr\}
+\frac{\mu_1\mu_3}{\rho^2\Lambda^2}\,\dif\phi^2,
\end{aligned}
\end{equation}
\begin{equation}
A=\frac{\sqrt{3}B\mu_1\mu_3}{2\rho^2\Lambda}\,\dif\phi,
\end{equation}
where $\Lambda=1+B^2\mu_1\mu_3/\rho^2$ and
\begin{equation}
H=C^2R_{23}^2+\frac{\rho^2\mu_3(\mu_1-\mu_2)^2}{\mu_1}.
\end{equation}
The correspondence with Appendix~\ref{app:spherical} is
\begin{equation}
 t=t_{\rm A},\qquad \phi=\varphi_{\rm A},\qquad \varphi=\phi_{\rm A},\qquad C_{\rm A}=-\frac{z_{21}}{z_{32}C}.
\end{equation}
The Weyl identity gives $H/(C^2R_{23}^2)=H_{\rm A}/R_{12}^2$, with the same $k^2$. The regular periods are $\Delta\phi=2\pi k$ and $\Delta\varphi'=2\pi k\sqrt{z_{21}/2}/z_{31}$, at fixed $t'=t+\varphi/C$. The condition $C^2>1$ becomes the rotation bound of Appendix~\ref{app:spherical}. The coalescence is taken before imposing ring balance.

\par\medskip\noindent\emph{Vacuum limit.}\quad
Send $z_1$ to $-\infty$ with $z_2,\ldots,z_5$ fixed, and set $t=\bar t/\sqrt{2z_{21}}$, $\phi=\sqrt{2z_{21}}\bar\phi$. The Harrison factor tends to unity and the Maxwell field vanishes locally. The phantom-point condition gives $C/\sqrt{2z_{21}}\to\sqrt{z_{32}/(2z_{43}z_{53})}$ for positive $C$. The limiting inverse-scattering construction agrees with that in Ref.~\cite{HongThesis}. The limiting metric is
\begin{equation}
\begin{aligned}[b]
\dif s^2={}&-\frac{\mu_3}{\mu_5}\,\dif\bar t^2+\frac{\mu_2\mu_5}{\mu_4}\,\dif\bar\phi^2-\frac{\mu_3\mu_4}{\mu_2}\,\dif\varphi^2+f_{\rm vac}(\dif\rho^2+\dif z^2)\\
&+\frac{R_{33}}{\mu_3 H}\left[\sqrt{\frac{z_{32}}{2z_{43}z_{53}}}\frac{\mu_5-\mu_3}{\mu_5}\,\dif\bar t
+\frac{\mu_4(\mu_2-\mu_3)}{\mu_2(\mu_4-\mu_3)}\,\dif\varphi\right]^2,
\end{aligned}
\end{equation}
\begin{equation}
H=\frac{z_{32}(\mu_5-\mu_3)^2}{2z_{43}z_{53}\mu_5}+\frac{\mu_4(\mu_2-\mu_3)^2}{\mu_2(\mu_4-\mu_3)^2},
\end{equation}
\begin{equation}
f_{\rm vac}=\left(\lim_{z_1\to-\infty}\frac{k^2}{2z_{21}}\right)
\frac{\mu_2\mu_5 R_{24}^2R_{34}R_{35}R_{45}}{\mu_4R_{23}R_{25}R_{22}R_{33}R_{44}R_{55}}
\left(1+\frac{2z_{43}z_{53}\mu_3^2\mu_4\mu_5 R_{23}^2}{z_{32}\mu_2R_{34}^2R_{35}^2}\right).
\end{equation}
The Killing determinant is $-\rho^2$. Introduce the vacuum-ring parameters
\begin{equation}
 \kappa^2=\frac{z_{52}+z_{42}}2,\qquad \mu=\frac{z_{54}}{z_{52}+z_{42}},\qquad
 \lambda=\frac{z_{52}-z_{32}}{z_{52}+z_{32}}.
\end{equation}
With $F(\xi)=1+\lambda\xi$ and $G(\xi)=(1-\xi^2)(1+\mu\xi)$, the reflected Weyl map is
\begin{equation}
 \rho^2=-\frac{4\kappa^4G(x)G(y)}{(x-y)^4},\qquad  z=\frac{z_4+z_5}2-\frac{\kappa^2(1-xy)[2+\mu(x+y)]}{(x-y)^2}.
\end{equation}
Writing $c^2=z_{32}/(2z_{43}z_{53})=(1-\lambda^2)/[8\kappa^2\lambda(\lambda-\mu)]$, the Killing components satisfy
\begin{equation}
 G_{\bar t\bar t}=-\frac{1+\lambda y}{1+\lambda x},\qquad 
 cG_{\bar t\varphi}=-\frac{(1-\lambda)(1-y)}{2(1+\lambda x)},\qquad  G_{\bar\phi\bar\phi}=\frac{2\kappa^2G(x)}{(x-y)^2}.
\end{equation}
Introduce the adapted time and conventional angular coordinates by
\begin{equation}
 t'=\bar t+\frac{\varphi}{c},\qquad
 (\widehat\phi,\widehat\varphi)=\frac{\sqrt{1-\lambda}}{1-\mu}(\bar\phi,\varphi),\qquad
 R^2=\frac{2\kappa^2(1-\mu)^2}{1-\lambda}.
\end{equation}
The corresponding standard Emparan--Reall metric is
\begin{equation}
\begin{aligned}[b]
 \dif s^2={}&-\frac{F(y)}{F(x)}\left(\dif t'-\mathcal C R\frac{1+y}{F(y)}\,\dif\widehat\varphi\right)^2\\
 &\qquad+\frac{R^2F(x)}{(x-y)^2}\left[-\frac{G(y)}{F(y)}\,\dif\widehat\varphi^2-\frac{\dif y^2}{G(y)}
 +\frac{\dif x^2}{G(x)}+\frac{G(x)}{F(x)}\,\dif\widehat\phi^2\right],
\end{aligned}
\end{equation}
\begin{equation}
 \mathcal C^2=\frac{\lambda(\lambda-\mu)(1+\lambda)}{1-\lambda}.
\end{equation}
The canonical determinant fixes the remaining angular component. The sign of $\mathcal C$ is chosen to agree with that of $c$. The transverse coefficient is fixed by the vacuum quadratures and the asymptotically flat normalisation $k^2/(2z_{21})\to1$. The regular exterior angular periods are $2\pi\sqrt{1-\lambda}/(1-\mu)$ at fixed $t'$. The limiting balance condition $z_{32}z_{52}=z_{42}^2$ becomes
\begin{equation}
 \lambda=\frac{2\mu}{1+\mu^2}.
\end{equation}
The horizon lies at $y=-1/\mu$, and the static limit is $\lambda=\mu$.

Both spherical limits thus describe the same Einstein--Maxwell black hole, with the angular directions interchanged. Appendix~\ref{app:spherical} gives an independent single-soliton construction and the correspondence with Cisterna~\cite{CisternaRotating2026}.

\section{Discussion}
The singular vacuum seeds used here extend the constructions of \cite{Cisterna2026,CisternaRotating2026} to ring horizons. The two choices of magnetic Killing direction give different conditions for equilibrium in the Bertotti--Robinson background.

In vacuum, rotation along the ring circle can compensate for the effective tension of the ring \cite{Blackfold1,Blackfold2}, whereas rotation on the two-sphere alone cannot remove the conical singularity of the Figueras ring. The balanced static and Figueras configurations obtained here instead resemble gravitationally distorted rings \cite{DistortedStatic,Tavayef}: the exterior geometry allows the relative opening angles of the axes to coincide. In the present case the geometry is supported by a self-gravitating Maxwell field.

The equilibrium mechanism differs from the dipole--field interaction of magnetised dipole rings \cite{DipoleRing,Ortaggio2005}. For magnetisation along the ring circle, the pullback of the Maxwell two-form to the natural horizon two-sphere vanishes identically. For magnetisation along the two-sphere azimuth, the pullback need not vanish pointwise, although its integral is zero. Thus the horizon-sphere flux vanishes in all four configurations, despite the nonzero background flux and electromagnetic stress. A nonzero magnetic dipole charge is not necessary for equilibrium in this background.

The two choices of magnetic Killing direction also lead to different horizon geometries. At fixed generating-seed data, the Harrison map suppresses the norm squared of the magnetising orbit by $\Lambda_H^{-2}$ and multiplies norms orthogonal to it by $\Lambda_H$. The ring-circle norm is therefore reduced for the longitudinal static and Figueras rings, and increased for the transverse static and Emparan--Reall rings. These comparisons refer to the singular generating seeds, with the ordinary vacuum rings recovered by the separate limits described above.
At fixed seed data and angular identifications the three intrinsic principal length factors are $\Lambda_H^{-1},\sqrt{\Lambda_H},\sqrt{\Lambda_H}$, so their product is unity and the local horizon volume element is unchanged. For longitudinal magnetisation the natural two-sphere metric is conformally rescaled; for transverse magnetisation its meridional length element is increased and its azimuthal circumference decreased wherever $\Lambda_H>1$. Changes of the regular angular periods must be included in comparisons of total areas or physical circumferences.

On the symmetric balanced branches of the longitudinal families, the ring circumference is greatest at the midpoint of the horizon rod and takes equal values at its endpoints. In the nonextremal vacuum static and Figueras rings it varies monotonically between the poles. At fixed turning points the normalised profile is unaffected by rotation on the two-sphere. The reflection symmetry follows from the symmetric balance condition.

For the Emparan--Reall ring, the ratio of angular velocity (with the axial generator normalised to period $2\pi$) to surface gravity increases relative to its vacuum value at fixed genuine rod separations in the axis-adapted frame. This comparison does not hold the intrinsic horizon geometry or conserved angular momentum fixed, and should not be interpreted as a general statement about the angular momentum required for equilibrium.

Exterior regularity and stable causality do not establish a maximal extension or dynamical stability. The instabilities of extended black objects and vacuum black rings \cite{GregoryLaflamme,FiguerasMurataReall,SantosWay} motivate a separate perturbation analysis of the balanced configurations. The boundary conditions appropriate to the magnetic product end differ from those of asymptotically flat spacetimes, and their effect on stability remains to be determined.

The construction relies on a hypersurface-orthogonal magnetic Killing field. Its extension to black lenses and doubly rotating rings \cite{HollandsYazadjiev,PomeranskySenkov} would generally require a transformation allowing twist of this field. Configurations with disconnected horizons \cite{BlackSaturn,DiRing} are another possible extension. Static black Saturn solutions in the magnetic
Bertotti--Robinson universe will be presented elsewhere. The horizon Komar charges calculated here are local quantities, not charges defined relative to the magnetic Bertotti--Robinson background. A covariant phase-space treatment \cite{IyerWald}, taking account of the reference geometry, angular identifications and allowed magnetic-flux variations, would permit comparisons at fixed physical charges. Related thermodynamic analyses can be found in \cite{HerdeiroKleihausKunzRadu,CopseyHorowitz,YazadjievNonFlat,YazadjievNedkova}.
\appendix
\section{An alternative construction of the rotating spherical black hole}\label{app:spherical}
\subsection{Construction}
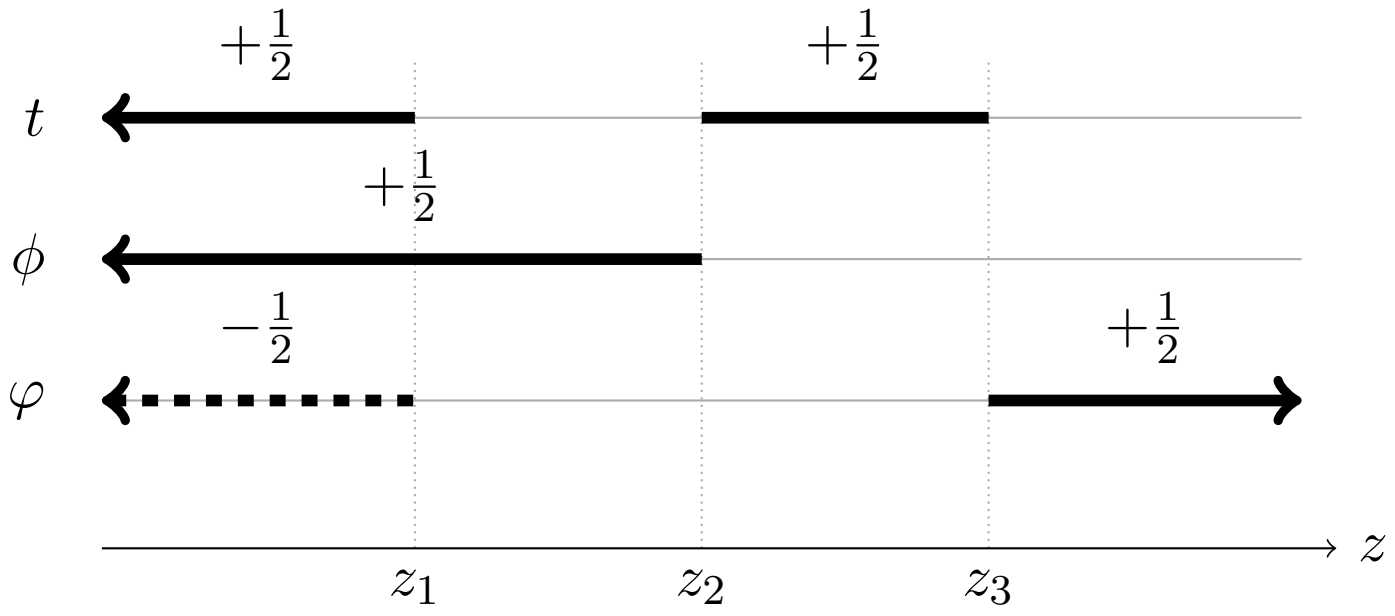
\begin{figure}[htbp]
\centering
\begin{tikzpicture}[x=1.15cm,y=0.85cm,font=\small]
\tikzset{positive/.style={line width=2.2pt},negative/.style={line width=2.2pt,dashed}}
\foreach \x/\i in {1.8/1,3.45/2,5.1/3}{\draw[gray!65,densely dotted] (\x,-0.35)--(\x,3.45);\node[below] at (\x,-0.35) {$z_\i$};}
\foreach \y/\n in {3/t,1.9/\phi,0.8/\varphi}{\draw[gray!65,thin] (0,\y)--(6.9,\y);\node[left] at (-0.2,\y) {$\n$};}
\draw[positive,<-] (0,3)--(1.8,3);\node[above=3pt] at (.9,3) {$+\frac12$};
\draw[positive] (3.45,3)--(5.1,3);\node[above=3pt] at (4.275,3) {$+\frac12$};
\draw[positive,<-] (0,1.9)--(3.45,1.9);\node[above=3pt] at (1.725,1.9) {$+\frac12$};
\draw[negative,<-] (0,.8)--(1.8,.8);\node[above=3pt] at (.9,.8) {$-\frac12$};
\draw[positive,->] (5.1,.8)--(6.9,.8);\node[above=3pt] at (6,.8) {$+\frac12$};
\draw[->] (0,-.35)--(7.1,-.35) node[right] {$z$};
\end{tikzpicture}
\caption{Signed-density rods of the static spherical vacuum seed.}\label{fig:spherical-seed}
\end{figure}

We give an alternative single-soliton construction of Cisterna's rotating spherical black hole~\cite{CisternaRotating2026}, to which the spherical limits in Secs.~3 and 4 can be related directly. We start from the static spherical vacuum seed with $z_1<z_2<z_3$ and Killing coordinates $(t,\phi,\varphi)$:
\begin{equation}
G_0=\operatorname{diag}\left(-\frac{\rho^2\mu_2}{\mu_1\mu_3},\frac{\rho^2}{\mu_2},\frac{\mu_1\mu_3}{\rho^2}\right),\qquad f_0=\frac{k^2\rho^2\mu_1\mu_3R_{12}R_{23}}{R_{11}R_{22}R_{33}R_{13}^2}.
\end{equation}
The signed rod densities are shown in Fig.~\ref{fig:spherical-seed}.
Remove a soliton at $z_2$ with vector $(0,1,0)$. The intermediate and generating matrices are
\begin{equation}
S=\operatorname{diag}\left(-\frac{\rho^2\mu_2}{\mu_1\mu_3},-\mu_2,\frac{\mu_1\mu_3}{\rho^2}\right),
\end{equation}
\begin{equation}
\Psi(\lambda)=\operatorname{diag}\left(\frac{(\bar\mu_1-\lambda)(\mu_2-\lambda)}{\mu_3-\lambda},-(\mu_2-\lambda),-\frac{\mu_3-\lambda}{\bar\mu_1-\lambda}\right).
\end{equation}
Here $\bar\mu_1=-\rho^2/\mu_1$. Reinsertion with vector $(C,1,0)$ gives
\begin{equation}
m=\left(\frac{C\mu_1(\mu_3-\mu_2)}{R_{12}},1,0\right)^T,\qquad G=S-\frac{R_{22}Smm^TS}{\mu_2^2m^TSm}.
\end{equation}
The determinant is $-\rho^2$. The dressed transverse coefficient is $f=f_0 H/R_{12}^2$, where
\begin{equation}
H=R_{12}^2+\frac{C^2\rho^2\mu_1(\mu_3-\mu_2)^2}{\mu_3}.
\end{equation}
Applying the Harrison transformation with arbitrary $B$ yields
\begin{equation}
\begin{aligned}[b]
\dif s^2={}&\Lambda\biggl\{-\frac{\rho^2\mu_2}{\mu_1\mu_3}\,\dif t^2-\mu_2\,\dif\phi^2
+\frac{R_{22}}{\mu_2 H}\left[\frac{C\rho^2(\mu_3-\mu_2)}{\mu_3}\,\dif t+R_{12}\,\dif\phi\right]^2\\
&\qquad+f(\dif\rho^2+\dif z^2)\biggr\}+\frac{\mu_1\mu_3}{\rho^2\Lambda^2}\,\dif\varphi^2,
\end{aligned}
\end{equation}
\begin{equation}
A=\frac{\sqrt3 B\mu_1\mu_3}{2(\rho^2+B^2\mu_1\mu_3)}\,\dif\varphi,\qquad \Lambda=1+B^2\frac{\mu_1\mu_3}{\rho^2}.
\end{equation}
The sign of $C$ fixes the rotation orientation. Interchanging $\phi$ and $\varphi$, including their periods, gives the equivalent solution rotating along the other azimuthal direction.
\subsection{Physical properties}
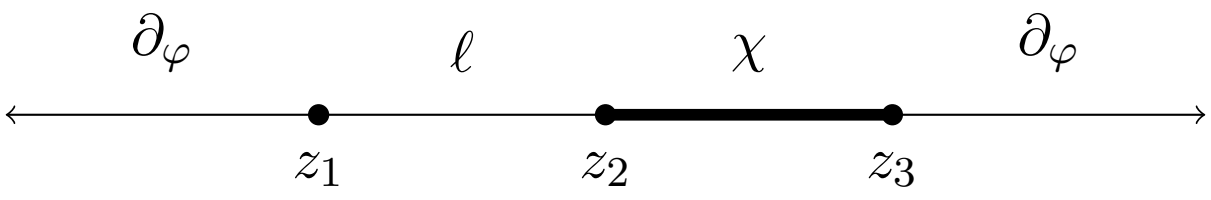
\begin{figure}[htbp]
\centering
\begin{tikzpicture}[x=1.15cm,y=.85cm,font=\small]
\draw[<-] (0,0)--(1.8,0);\draw (1.8,0)--(3.45,0);\draw[line width=2.2pt] (3.45,0)--(5.1,0);\draw[->] (5.1,0)--(6.9,0);
\foreach \x/\i in {1.8/1,3.45/2,5.1/3}{\fill (\x,0) circle (2pt);\node[below=3pt] at (\x,0) {$z_\i$};}
\node[above=4pt] at (.9,0) {$\partial_\varphi$};\node[above=4pt] at (2.625,0) {$\ell$};\node[above=4pt] at (4.275,0) {$\chi$};\node[above=4pt] at (6,0) {$\partial_\varphi$};
\end{tikzpicture}
\caption{Physical rods of the rotating spherical black hole.}\label{fig:spherical-physical}
\end{figure}

The finite spacelike rod has generator $\ell=\partial_\phi+Cz_{32}\partial_t/z_{21}$, and the horizon generator before adaptation is $\partial_t-C\partial_\phi$. Set $t'=t-Cz_{32}\phi/z_{21}$ and $\phi'=\phi$. The physical rods are shown in Fig.~\ref{fig:spherical-physical}.
The finite-axis opening coefficient is unchanged by dressing: the leading axial norm and $f$ acquire the same factor $H/R_{12}^2$. The two exterior magnetic coefficients are $1/(k^2B^6)$ and $1/k^2$. Hence simultaneous open-axis regularity requires
\begin{equation}
B^2=1,\qquad \Delta\varphi=2\pi k,\qquad \Delta\phi'=\frac{2\pi k\sqrt{z_{21}/2}}{z_{31}}.
\end{equation}
There is no further rod-length balance condition. These identifications are imposed at fixed $t'$. The horizon is bounded by independent primitive angular generators and has topology $S^3$. Open-axis regularity alone does not prove smooth extension at every endpoint.
With unit adapted time component the horizon generator is $\chi=\partial_{t'}+\Omega_H\partial_{\phi'}$. The open-horizon quantities are
\begin{equation}
\begin{gathered}
\Omega_H=-\frac{Cz_{21}}{z_{21}+C^2z_{32}},\\
\kappa_H=\frac{\sqrt{2}z_{21}z_{31}}{k\sqrt{z_{32}}(z_{21}+C^2z_{32})},\quad
\mathcal A_H=\frac{kz_{32}^{3/2}(z_{21}+C^2z_{32})\Delta\phi'\Delta\varphi}{\sqrt{2}z_{21}z_{31}}.
\end{gathered}
\end{equation}
Indeed the horizon determinant is $k^2z_{32}(1+C^2z_{32}/z_{21})^2/(2z_{31}^2)$, with the Harrison factors cancelling. Thus $\kappa_H\mathcal A_H=z_{32}\Delta\phi'\Delta\varphi$. The temperature and entropy are $\kappa_H/(2\pi)$ and $\mathcal A_H/(4G_5)$. The horizon Komar expressions obtained from the stationary block are
\begin{equation}
J_\phi=-\frac{Cz_{32}^2(z_{21}+C^2z_{32})(\Delta\phi')^2\Delta\varphi}{16\pi^2G_5z_{21}^2},\qquad
M_H=\frac{3z_{32}(z_{21}+C^2z_{32})\Delta\phi'\Delta\varphi}{16\pi G_5z_{21}}.
\end{equation}
These satisfy the gravitational horizon Smarr identity $M_H=3\kappa_H\mathcal A_H/(16\pi G_5)+3\widehat\Omega_H J_\phi/2$, where $\widehat\Omega_H=2\pi\Omega_H/\Delta\phi'$ and $J_\phi$ refers to the primitive axial generator. The second angular momentum and electric charge vanish. For $B=1$ the magnetic flux magnitude is $\sqrt3\pi k$ and the local asymptotic radii are $k$ and $k/2$, since the dressing ratio tends to unity.

The admissible rotation range is $C^2z_{32}^2<z_{21}^2$; see the correspondence below and the exterior analysis in \cite{CisternaRotating2026}.

\par\medskip\noindent\emph{Limiting geometries.}\quad
At $C=0$ the static spherical magnetic solution is recovered for arbitrary $k$ and $B$. The spherical limits of Secs.~3 and 4 are related to this solution by the transformations given there.

For the vacuum limit take $z_1\to-\infty$, $k^2/(2z_{21})\to1$ and $C/\sqrt{2z_{21}}\to c$, with $z_2,z_3$ fixed. Set $t=\bar t/\sqrt{2z_{21}}$, $\varphi=\sqrt{2z_{21}}\,\bar\varphi$. The Maxwell field vanishes for fixed $B$. The limiting BZ column is $(c(\mu_3-\mu_2),1,0)^T$, in agreement with the vacuum inverse-scattering construction in Ref.~\cite{HongThesis}. Introduce prolate spheroidal coordinates
\begin{equation}
\rho=\alpha\sqrt{(x^2-1)(1-y^2)},\quad z=\tfrac12(z_2+z_3)+\alpha xy,\quad \alpha=\tfrac12 z_{32}.
\end{equation}
Then $\mu_2=\alpha(x-1)(1-y)$ and $\mu_3=\alpha(x+1)(1-y)$. With $T=\bar t+b\phi$, $b=-2cz_{32}$ and $m=z_{32}+2c^2z_{32}^2$, the metric takes the singly rotating Myers--Perry form \cite{MyersPerry}:
\begin{equation}
\begin{aligned}[b]
\dif s^2={}&-\dif T^2+\frac{4m}{4\alpha x-b^2y+2m}\left(\dif T-\frac{b(1+y)}2\,\dif\phi\right)^2\\
&\qquad+\frac{1+y}{4}(4\alpha x+2m+b^2)\,\dif\phi^2
+\frac{1-y}{4}(4\alpha x+2m-b^2)\,\dif\bar\varphi^2\\
&\qquad+\frac{4\alpha x-b^2y+2m}{8}\left(\frac{\dif x^2}{x^2-1}+\frac{\dif y^2}{1-y^2}\right).
\end{aligned}
\end{equation}
Here $2m-b^2=4\alpha$, and the regular periods tend to $2\pi$ at fixed $T$. The horizon quantities tend to $\Omega=b/(2m)$, $\kappa=\sqrt{2m-b^2}/(2m)$ and $\mathcal A=4\pi^2m\sqrt{2m-b^2}$. The corresponding Komar charges are $J=\pi mb/(2G_5)$ and $M=3\pi m/(4G_5)$. The static vacuum limit is Schwarzschild--Tangherlini. Taking $z_3\to z_2$ at fixed $C,k,z_{21}$ instead removes the dressing and recovers the magnetic Bertotti--Robinson background with the limiting regular periods.

\subsection{Correspondence with Cisterna's solution}
To relate this solution to that of Cisterna \cite{CisternaRotating2026}, choose $k^2=2z_{21}$ and translate the Weyl coordinate so that $z_2=0$. The parameter correspondence is
\begin{align}
 d&=z_{21},\qquad \ell=z_{32},\qquad D=z_{31},\\
 a&=-\sqrt{2/z_{21}}\,Cz_{32},\qquad M=z_{32}+C^2z_{32}^2/z_{21},\\
 B_{\rm C}&=\sqrt{3/(2z_{21})}\,B,\qquad \zeta=1-C^2z_{32}^2/z_{21}^2.
\end{align}
The Killing coordinates are related by
\begin{equation}
 t'=\sqrt{\frac{\zeta}{2z_{21}}}\,t_{\rm C},\qquad
 \phi'=\frac{\psi_{\rm C}-at_{\rm C}/(2z_{21})}{\sqrt{\zeta}},\qquad
 \varphi=\sqrt{2z_{21}}\,\varphi_{\rm C}.
\end{equation}
The angular shift relates the axis-adapted frame to Cisterna's asymptotically nonrotating frame. The vacuum dressing reduces to the single nontrivial pole at $z_2$ after elimination of the two trivial poles; the Harrison factors and potentials coincide under the displayed rescalings. The regularity analysis of the equivalent solution is given in \cite{CisternaRotating2026}.

\section*{AI Use Disclosure}

During the preparation of this work, the author used
OpenAI's ChatGPT to assist with analytical and symbolic
calculations, particularly in the analysis of local
extensions, exterior regularity and causality, as well as
with literature searches, figure preparation and manuscript editing.
The author takes full responsibility for the scientific
content of this work.

\end{document}